\documentclass[
    aps,
    prl,
    reprint,
    superscriptaddress,
    longbibliography
]{revtex4-2}

\usepackage{amsmath,amssymb,amsfonts}
\usepackage{bm}
\usepackage{graphicx}
\usepackage{mathtools}
\usepackage{braket}
\usepackage{xcolor}
\usepackage{hyperref}
\usepackage{amsthm}
\newtheoremstyle{aps}{\topsep}{\topsep}{\normalfont}{\parindent}{\itshape}{---}{0pt}%
  {\thmname{#1}\thmnumber{ #2}\thmnote{ (#3)}}
\theoremstyle{aps}
\newtheorem{theorem}{Theorem}
\newtheorem{corollary}{Corollary}
\renewenvironment{proof}[1][Proof]{\par\textit{#1}---\ignorespaces}{\par}
\newcommand{\appendixhead}[2]{\par\setcounter{equation}{0}%
  \renewcommand{\theequation}{#1\arabic{equation}}%
  \renewcommand{\theHequation}{#1\arabic{equation}}%
  \textit{Appendix #1: #2}---\ignorespaces}

\newcommand{\Tr}{\operatorname{Tr}}

\begin{document}

\title{
Resummation Freedom and Memory in Open Quantum Systems}

\author{Sirui Chen}

\author{Jiahao Chen}

\author{Dragomir Davidovi\'c}
\email{dragomir.davidovic@physics.gatech.edu}

\affiliation{School of Physics, Georgia Institute
of Technology, Atlanta, Georgia 30332, USA}

\begin{abstract}
How much memory of its initial state does an open quantum system retain at long times? We show that finite-order perturbation theory cannot uniquely answer this question. The mapping from Nakajima--Zwanzig memory kernels to finite-order time-local expansions is many-to-one, allowing different intermediate propagators and hence different asymptotic dynamics. This resummation freedom persists at any finite perturbative order and is encoded in the amplitude and phase of the Khalfin tail. Numerically exact uniTEMPO simulations of the spin--boson model with power-law spectral densities favor memoryless intermediate propagation but reveal a super-memoryless regime at strong dephasing, where the Khalfin tail is suppressed beyond the memoryless prediction.
\end{abstract}

\maketitle
\let\SMsavedaddcontentsline\addcontentsline
\renewcommand{\addcontentsline}[3]{}

The exchange of information between a quantum system
and its environment is central to non-Markovian quantum
dynamics~\cite{RivasHuelga2012,Breuer2016}.
At long times, the fate of this information can be
particularly sensitive to low-frequency environmental
modes~\cite{Leggett1987,Ithier2005}.

Approaches to long-time dynamics include influence
functionals~\cite{Leggett1987}, stochastic equations~\cite{DiosiStrunz1997},
equilibrium correlation functions~\cite{SassettiWeiss1990},
memory kernels~\cite{divincenzo2005rigorous,ShiGeva2003,Lyu2023},
real-time renormalization~\cite{KashubaSchoeller2013,Lindner},
and diagrammatic and cumulant resummations~\cite{Slutskin2011,Scarlatella2024,Jankovic2024,Davidovic2026}.
Their predictions differ. In the spin--boson model (SBM),
algebraic coherence tails~\cite{Chakravarty1984,Davidovic2026}
contrast with exponentially damped tails~\cite{Lindner}.
Even algebraic tails differ in amplitude and phase:
in the unbiased SBM, the Born kernel~\cite{divincenzo2005rigorous}
yields a Khalfin tail governed by the real part of the
bath correlation function (BCF), whereas memoryless intermediate
propagation yields one governed solely by its imaginary part.
Memoryless intermediate propagation does not
imply Markovian reduced dynamics.

Here we identify a fundamental obstruction to reconstructing
asymptotic dynamics from finite-order perturbation theory.
We resum resonant non-Born corrections to infinite order
by constructing Nakajima--Zwanzig (NZ) memory kernels
that reproduce the leading late-time dependence of the
microscopic TCL$_4$ generator~\cite{BreuerHeinz-Peter1961-2007TToO,Crowder}.
Yet the matching is many-to-one, a nonuniqueness we call
\emph{resummation freedom}.
Rooted in the noncommutativity
of the weak-coupling and long-time
limits~\cite{trushechkin2022open,becker2022canonically},
it survives at any finite perturbative order.

Memoryless and memory-retaining intermediate propagation
can be made perturbatively indistinguishable to arbitrarily
high finite order, despite producing qualitatively different
asymptotic dynamics. The amplitude and phase of the
Khalfin tail thus provide a probe of information transport
in operator space.

Numerically exact uniTEMPO~\cite{Strathearn2018,link2024open} simulations
of the SBM with power-law spectral densities favor memoryless, Davies-like~\cite{davies1974} intermediate
propagation at weak dephasing but reveal a
\emph{super-memoryless} regime at strong dephasing,
with Khalfin tails suppressed beyond the memoryless
prediction.

We consider an arbitrary $N$-dimensional quantum system coupled to multiple independent Gaussian thermal baths at a common inverse temperature $\beta$. The total Hamiltonian is
\begin{equation}
    H=H_S+\sum_\alpha H_{B_\alpha}+\sum_\alpha A_\alpha\otimes B_\alpha,
\end{equation}
where $H_S$ is a nondegenerate system Hamiltonian, $A_\alpha$ and $B_\alpha$ are Hermitian, and the coupling strength $\lambda$ is absorbed into $B_\alpha=O(\lambda)$. We assume that all excited states can decay and restrict the coupling operators $A_\alpha$ to those for which the reduced dynamics has a unique stationary state. We take a factorized initial state,
\begin{equation}
    \rho_{\rm tot}(0)=\rho(0)\bigotimes_\alpha\rho_{B_\alpha},
\end{equation}
where $\rho_{B_\alpha}=e^{-\beta H_{B_\alpha}}/Z_{B_\alpha}$ and $\Tr_{B_\alpha}(B_\alpha\rho_{B_\alpha})=0$. The BCFs are
\begin{equation}
    C_\alpha(\tau)=\Tr_{B_\alpha}\left[B_\alpha(\tau)B_\alpha(0)\rho_{B_\alpha}\right],
\end{equation}
with $B_\alpha(\tau)=e^{iH_{B_\alpha}\tau}B_\alpha e^{-iH_{B_\alpha}\tau}$. We use units in which $\hbar=k_B=1$.

To investigate the leading Khalfin dynamics, we consider NZ master equations of the form
\begin{equation}
    \dot{\Lambda}(t)=\mathcal L_0\Lambda(t)
    +\epsilon\int_0^t d\tau\,J^S(\tau)\Lambda(t-\tau),
    \qquad \Lambda(0)=\mathbf{1},
    \label{eq:NZ}
\end{equation}
where $\mathcal L_0=-\mathrm{i}[H_S,\cdot\,]$, $\Lambda(t)$ is the reduced dynamical map, defined by $\rho(t)=\Lambda(t)\rho(0)$, and $J^S(\tau)$ is a stationary Schr\"odinger-picture memory kernel. The parameter $\epsilon$ counts powers of the kernel; since $J^S=O(\lambda^2)$, terms of order $\epsilon^n$ are of order $\lambda^{2n}$.

Let $P_b$ denote the spectral projectors of $\mathcal H_0=[H_S,\cdot\,]=\mathrm{i}\mathcal L_0=\sum_b bP_b$. In particular, $P\equiv P_0$ and $Q=\mathbf{1}-P$ denote the population and coherence projections, respectively. We define the finite-time self-energy and its divided difference as
\begin{align}
    \Sigma_t(z)&=\int_0^t d\tau\,J^S(\tau)e^{\mathrm{i}z\tau},\\
    \Sigma_t[b,c]&=
    \begin{cases}
        \dfrac{\Sigma_t(b)-\Sigma_t(c)}{b-c}, & b\neq c,\\[6pt]
        \Sigma'_t(b), & b=c,
    \end{cases}
\end{align}
and write $\Delta\Sigma_{t,s}(z)=\Sigma_t(z)-\Sigma_s(z)$.

\begin{theorem}[Memory kernel to time-local generator]
\label{thm:NZtoTCL}
For a finite-dimensional system and a locally integrable stationary memory kernel, the formal time-local generator associated with Eq.~\eqref{eq:NZ} is
\begin{equation}
    \dot{\Lambda}\Lambda^{-1}=\mathcal L_0+\epsilon D_1(t)+\epsilon^2 D_2(t)+O(\epsilon^3),
\end{equation}
where $D_1(t)=\sum_b\Sigma_t(b)P_b$ and $D_2(t)=D_{\mathrm{FD}}(t)+D_{\mathrm{hist}}(t)$. The finite-difference and history contributions are
\begin{align}
    D_{\mathrm{FD}}(t)&=\mathrm{i}\sum_{b,c}\Sigma_t[b,c]P_c\Sigma_t(b)P_b,
    \label{eq:FD}\\
    D_{\mathrm{hist}}(t)&=\sum_{b,c}\int_0^t d\tau\,e^{-\mathrm{i}(c-b)\tau}
    \Delta\Sigma_{t,t-\tau}(b)P_c\Delta\Sigma_{t,\tau}(c)P_b.
    \label{eq:history}
\end{align}
The resonant frequency-derivative contribution, obtained from the $b=c$ terms of Eq.~\eqref{eq:FD}, is
\begin{equation}
    D_{\mathrm{res}}(t)=\mathrm{i}\sum_b\Sigma'_t(b)P_b\Sigma_t(b)P_b.
    \label{eq:NZresonant}
\end{equation}
\end{theorem}
The proof is given in the Supplemental Material~\cite{SM}.

Subscripts on $D_n$ count powers of the memory kernel, whereas superscripts on $D^{(2n)}$ denote the microscopic TCL$_{2n}$ generator at order $\lambda^{2n}$. We write
\begin{equation}
    \mathcal D(t)=\sum_b P_bD^{(2)}(t)P_b,
    \qquad
    \mathcal D_\infty=\lim_{t\to\infty}\mathcal D(t),
    \label{eq:secular}
\end{equation}
for the secular projection of the TCL$_2$ generator and its asymptotic limit.

\begin{corollary}[Resonant frequency variation]
Let $\Sigma_t(\mathcal H)$ denote the operator-valued extension of $\Sigma_t(z)$. Since $J^S=J^S_{\rm B}+O(\lambda^4)$, the secular projection of $D_1(t)$ coincides at second order with $\mathcal D(t)$, and the resonant contribution is the first variation of $\Sigma_t$ at $\mathcal H_0$ in the secular direction:
\begin{equation}
    D_{\mathrm{res}}(t)=\mathrm{d}\Sigma_t(\mathcal H_0)[\mathrm{i}\mathcal{D}(t)].
    \label{eq:resonant_variation}
\end{equation}
\end{corollary}
The resonant ($b=c$) contributions carry the leading late-time dependence of the time-local generator; nonresonant contributions are subleading. We constrain the memory kernel by matching this leading late-time dependence to that of the microscopic TCL$_4$ generator, whose resonant contributions are derived in the Supplemental Material.

We consider memory kernels of the form
\begin{equation}
    J_G^S(\tau)=\sum_\alpha\mathcal{B}_\alpha G(\tau)\mathcal{M}_\alpha(\tau),
    \label{eq:general_kernel}
\end{equation}
where
\begin{align}
    \mathcal{B}_\alpha&= A_{\alpha,R}-A_{\alpha,L},\\
    \mathcal{M}_\alpha(\tau)&= C_\alpha(\tau)A_{\alpha,L}-C_\alpha^*(\tau)A_{\alpha,R},
\end{align}
and $A_{\alpha,L(R)}$ denote left (right) multiplication by $A_\alpha$.

We consider the class of secular intermediate propagators satisfying, at fixed $\tau$,
\begin{align}
    [G(\tau),\mathcal L_0]&=0, \label{eq:contraction_constraintsS}\\
    G(\tau)&=e^{\mathcal L_0\tau}\left[1+\tau\mathcal D_\infty+O(\lambda^4)\right],
    \label{eq:contraction_constraints}
\end{align}
with $\mathcal D_\infty$ defined in Eq.~\eqref{eq:secular}. The Born memory kernel $J_{\mathrm B}^S(\tau)$ corresponds to the free intermediate propagator $G(\tau)=e^{\mathcal L_0\tau}$~\cite{divincenzo2005rigorous} and does not satisfy Eq.~\eqref{eq:contraction_constraints}.

Although $\mathcal L_0+\mathcal D_\infty$ is the Markovian
(Davies) generator~\cite{davies1974}, the constraints admit
a much broader class of intermediate propagators, which
need not even satisfy the composition law. For example,
$G(\tau)=e^{(\mathcal L_0+\mathcal D_\infty)\tau}$
and
$G(\tau)=e^{\mathcal L_0\tau}
(\mathbf 1+e^{2\tau\mathcal D_\infty})/2$
both satisfy Eqs.~\eqref{eq:contraction_constraintsS} and~\eqref{eq:contraction_constraints}.
The former is memoryless, whereas the latter retains memory indefinitely. Physically, it is
\emph{semiballistic}: half free propagation and half
Markovian propagation with doubled dissipative rates.

Expanding through fourth order,
\begin{equation}
    J_G^S(\tau)=J_{\mathrm B}^S(\tau)
    +\tau\sum_\alpha\mathcal{B}_\alpha e^{\mathcal L_0\tau}\mathcal{D}_\infty\mathcal{M}_\alpha(\tau)
    +O(\lambda^6).
    \label{eq:general_kernel_expansion}
\end{equation}
Combining the fourth-order contribution with the resonant terms generated by the NZ-to-TCL$_4$ conversion, Eq.~\eqref{eq:NZresonant}, gives
\begin{align}
    D_{G,\mathrm{res}}^{(4)}(t)={}&
    \sum_\alpha\int_0^t d\tau\,\tau\,\mathcal{B}_\alpha e^{\mathcal L_0\tau}
    \notag\\
    &\times\left[\mathcal{D}_\infty\mathcal{M}_\alpha(\tau)-\mathcal{M}_\alpha(\tau)\mathcal{D}(t)\right]
    e^{-\mathcal L_0\tau}.
    \label{eq:kernel_resonant_derivatives}
\end{align}
By reorganizing the terms governing the leading
late-time dependence of TCL$_4$ obtained in
Ref.~\cite{Crowder}, we identify the corresponding
commutator structure:
\begin{align}
    D_{\mathrm{res}}^{(4)}(t)={}&
    \sum_\alpha\int_0^t d\tau\,\tau\,\mathcal{B}_\alpha e^{\mathcal L_0\tau}
    \notag\\
    &\times\left[\mathcal{D}(t)\mathcal{M}_\alpha(\tau)-\mathcal{M}_\alpha(\tau)\mathcal{D}(t)\right]
    e^{-\mathcal L_0\tau}.
    \label{eq:microscopic_resonant_derivatives}
\end{align}

\paragraph{Interpretation.}
The NZ and TCL formulations are exact representations of the same reduced dynamics, but they organize the perturbative expansion differently. Equations~\eqref{eq:kernel_resonant_derivatives} and~\eqref{eq:microscopic_resonant_derivatives} show how the two formulations meet in the leading late-time dynamics: one term is generated by dressing the intermediate propagator, while the other arises from the NZ-to-TCL conversion.

Equations~\eqref{eq:kernel_resonant_derivatives} and~\eqref{eq:microscopic_resonant_derivatives} differ only by $\mathcal D(t)\to\mathcal D_\infty$ in the first term. For a BCF decaying as $t^{-(s+1)}$, $\mathcal D(t)-\mathcal D_\infty=O(t^{-s})$, so this difference is suppressed by $t^{-s}$ and does not affect the leading late-time matching.

These constraints admit qualitatively different
asymptotic dynamics even when thermodynamic consistency
is imposed (Supplemental Material).

We separate the intermediate propagation into its population and coherence components,
\begin{equation}
    G(\tau)=G_P(\tau)+G_Q(\tau),
\end{equation}
where $G_P=PGP$ and $G_Q=QGQ$. We retain the Davies propagator in the coherence sector,
\begin{equation}
    G_Q(\tau)=e^{(\mathcal L_0+\mathcal D_Q)\tau}Q,
\end{equation}
where $\mathcal D_Q=Q\mathcal D_\infty Q$, and exploit resummation freedom in the population sector.

\textit{Memoryless limit.---}
We first consider the full Davies intermediate propagator,
\begin{equation}
    G_P(\tau)=E_P(\tau)=e^{\mathcal D_P\tau}P,
\end{equation}
where $\mathcal D_P=P\mathcal D_\infty P$. The asymptotic intermediate propagator is
\begin{equation}
    \Pi_\beta\rho=\rho_\beta\Tr\rho,
    \qquad
    \rho_\beta=(1/Z)e^{-\beta H_S}.
\end{equation}
Consequently, the leading long-time contribution to the memory kernel takes the simple form
\begin{equation}
    J^{S,\rm ML}_{\rm Kh}(\tau)\rho=\sum_\alpha
    [C_\alpha(\tau)-C_\alpha^*(\tau)]\mathcal B_\alpha\rho_\beta\Tr(A_\alpha\rho).
    \label{eq:scattering_kernel}
\end{equation}
Only the imaginary component of the BCF survives the stationary projection. This result holds at arbitrary temperature and does not require vanishing diagonal elements of the coupling operators.

To illustrate the implications of this kernel, we derive the Khalfin map for traceless initial operators from the low-frequency expansion of the Laplace-domain resolvent; the general case is treated in the Supplemental Material:
\begin{align}
    \Lambda_{\rm Kh}^{\rm ML}(t)\rho=\sum_\alpha
    &[C_\alpha(t)-C_\alpha^*(t)]\mathcal R_{\rm ML}\mathcal B_\alpha\rho_\beta
    \notag\\
    &\times\Tr(A_\alpha\mathcal R_{\rm ML}\rho),
    \label{eq:general_scattering_khalfin}
\end{align}
where $\mathcal R_{\rm ML}=-[\mathcal L_0+\int_0^\infty d\tau\,J^S(\tau)]^{-1}$ is the zero-frequency resolvent of Eq.~\eqref{eq:NZ} with the memoryless kernel, restricted to traceless operators. Each independent bath selects a single asymptotic readout direction in operator space. Consequently, the rank of the leading Khalfin map is bounded by the number of independent baths.

Introducing
\begin{equation}
    X_{\alpha n,+}=\sum_{m\ne n}\frac{(A_\alpha)_{mn}}{E_m-E_n}|m\rangle\langle n|,
\end{equation}
with $X_{\alpha n,-}=X_{\alpha n,+}^\dagger$ and $X_{\alpha n}=X_{\alpha n,+}+X_{\alpha n,-}$, we define the thermal readout operator
\begin{equation}
    X_{\alpha,\beta}=\sum_n w_n X_{\alpha n},
    \qquad
    w_n=(1/Z)e^{-\beta E_n}.
\end{equation}
For coupling operators with vanishing diagonal elements, the coherence-to-coherence Khalfin map reduces, to leading order in the coupling, to
\begin{align}
    \Lambda_{{\rm Kh},QQ}^{\rm ML}(t)\rho=\sum_\alpha X_{\alpha,\beta}
    &[C_\alpha(t)-C_\alpha^*(t)]
    \notag\\
    &\times\Tr[(Y_{\alpha,-}-Y_{\alpha,+})\rho],
    \label{eq:scattering_khalfin}
\end{align}
where
\begin{equation}
    Y_{\alpha,+}=\sum_{E_m>E_n}\frac{(A_\alpha)_{mn}}{E_m-E_n}|m\rangle\langle n|,
    \qquad
    Y_{\alpha,-}=Y_{\alpha,+}^\dagger.
\end{equation}

\textit{Memory-retaining limit.---}
We next construct an alternative intermediate propagator at zero temperature, assuming vanishing diagonal elements of the coupling operators; extensions are discussed in the Supplemental Material. We introduce the trace-preserving asymptotic propagator acting on the population sector, $F_0=F_0P$,
\begin{equation}
    F_0p_n=\delta_{n0}p_0+(1-\delta_{n0})\frac{\mathbf{1}}{N},
    \label{eq:coherent_intermediary}
\end{equation}
where $p_n=|n\rangle\langle n|$. The asymptotic propagator retains a fraction $(N-1)/N$
of the collective population mode $p_0-\mathbf1/N$,
while erasing population differences between excited
states. The term $\mathbf1/N$ is immaterial for the
Khalfin map, since $\mathcal B_\alpha\mathbf1=0$.

To preserve the matching constraints while recovering
$F_0$ asymptotically, we introduce
\begin{equation}
    G_P(\tau)=E_P(\tau)+(F_0-\Pi_0)(1-e^{-\gamma\tau})^2,
    \label{eq:coherent_propagator}
\end{equation}
where $\gamma=O(\lambda^2)$ is a characteristic
population relaxation rate. The correction enters
at $O(\lambda^4)$, leaving the TCL$_4$ matching
constraints unaffected.
For a two-level system with $\gamma$ equal to the
population relaxation rate, this reduces to
$G_P(\tau)=(P+e^{2\mathcal D_P\tau}P)/2$,
recovering the second example above, restricted to the population sector.

The corresponding coherence-to-coherence Khalfin map is, to leading order in the coupling (Supplemental Material),
\begin{align}
    \Lambda_{{\rm Kh},QQ}^{\rm MR}(t)\rho=\sum_\alpha X_{\alpha 0}\big[
    &C_\alpha(t)\Tr(X_{\alpha 0,-}\rho)
    \notag\\
    +&C_\alpha^*(t)\Tr(X_{\alpha 0,+}\rho)\big].
    \label{eq:coherent_khalfin}
\end{align}
Unlike in the memoryless limit, the real part of the BCF contributes to the leading Khalfin tail.

\textit{Resummation freedom.---}
We interpolate between these two limits through
\begin{equation}
    G_{P,W}(\tau)=E_P(\tau)+(1-W)(F_0-\Pi_0)(1-e^{-\gamma\tau})^2.
    \label{eq:interpolated_propagator}
\end{equation}
The scattering parameter $W$ interpolates between the
memoryless ($W=1$) and memory-retaining ($W=0$) limits
without affecting the TCL$_4$ matching constraints.

\begin{figure}[t]
    \centering
    \includegraphics[width=0.9\columnwidth]{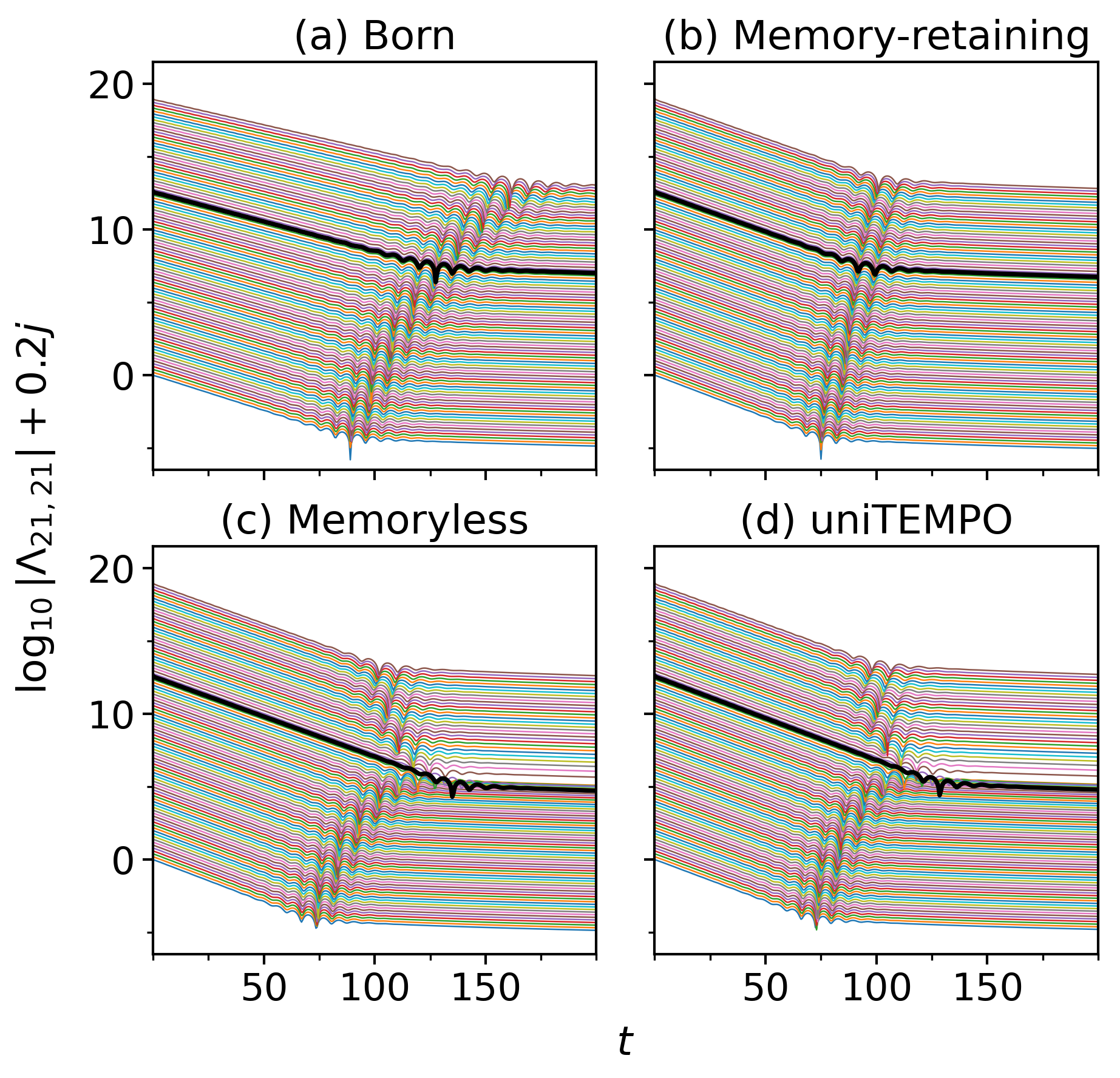}
    \caption{
Khalfin transition in the unbiased SBM: (a) Born, (b) memory-retaining, (c) memoryless, and (d) uniTEMPO. Curves show $\log_{10}|\Lambda_{21,21}(t)|$ for 96 spectral exponents $0.6\leq s\leq1.2$, offset by $0.2$; black curves: $s\simeq1$. The coupling approximately equalizes the exponential decay rates. Fitted $|W-1|\lesssim10^{-3}$ for all $s$ (Supplemental Material).
Parameters: $\Delta=1$, $\omega_c=10$, $T=0$, $\delta t=0.1$; details in the Supplemental Material.
    }
    \label{fig:khalfin}
\end{figure}

For the SBM with $H_S=\Delta\sigma_z/2$ and $A=\sigma_x/2$, the interpolated Khalfin map in the $(\sigma_x,\sigma_y)$ basis is
\begin{equation}
    \Lambda_{{\rm Kh},W}(t)=\frac{1}{2\Delta^2}
    \begin{pmatrix}
        (1-W)C_R(t)&(1+W)z_\beta C_I(t)\\
        0&0
    \end{pmatrix},
    \label{eq:SBM_Khalfin}
\end{equation}
where $C_{R(I)}$ denotes the real (imaginary) part of the BCF, and $z_\beta=\tanh \frac{\beta\Delta}{2}$. The $W=0$ limit recovers the previous resummation~\cite{Davidovic2026}. Formally setting $W=-1$ reproduces the Born Khalfin map~\cite{divincenzo2005rigorous}. Comparison with uniTEMPO dynamics~\cite{link2024open} favors $W=1$ (Fig.~\ref{fig:khalfin}).

A fit-free test is provided by the singular values $\sigma_1\geq\sigma_2\geq\sigma_3$ of the map restricted to traceless operators. At early times $\sigma_1\simeq\sigma_2$ are the coherence modes, and the Khalfin transition coincides with the collapse onto a single Khalfin mode, $\sigma_2/\sigma_1\to0$.

\begin{figure}[t]
    \centering
    \includegraphics[width=0.9\columnwidth]{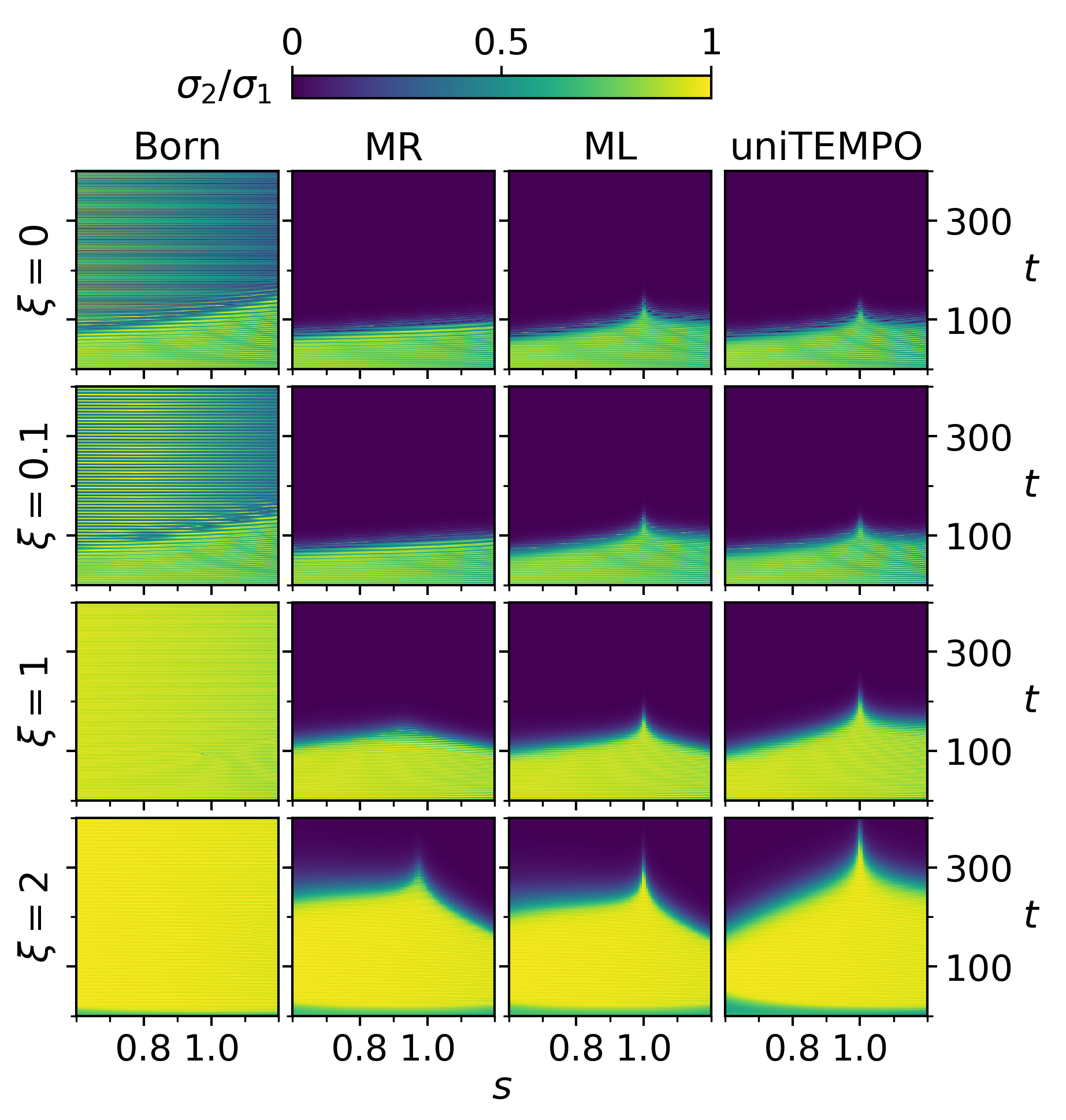}
 \caption{
Khalfin transition as the collapse onto a single Khalfin mode. Color: singular-value ratio $\sigma_2/\sigma_1$ of the map restricted to traceless operators, versus $s$ and $t$; values near 0 indicate the collapse. Columns: Born, memory-retaining (MR), memoryless (ML), and uniTEMPO. The three NZ
kernels include the instantaneous thermodynamic correction
(Supplemental Material). Rows: dephasing $\xi=0,\,0.1,\,1,\,2$; $t\leq400$. At weak dephasing, the cusp at $s=1$ discriminates the memoryless from the memory-retaining limit. Parameters as in Fig.~\ref{fig:khalfin}.
}
    \label{fig:projectivity}
\end{figure}

Figure~\ref{fig:projectivity} shows this collapse versus
$s$, $t$, and dephasing $\xi$, introduced by a bias along
the coupling at fixed coupling strength (Leggett
parametrization), $H_S=(\Delta/2)(\sigma_z+\xi\sigma_x)$,
$A=\sigma_x/2$ at zero temperature; a fraction
$\xi^2/(1+\xi^2)$ of the coupling then commutes with $H_S$
and dephases without inducing transitions.
In the memoryless limit, the Khalfin tail is governed by
$C_I(t)\propto\sin[\pi(s+1)/2]$, whose leading coefficient
vanishes at the Ohmic point; the transition is thereby
delayed, producing a cusp at $s=1$.
At weak dephasing, the memory-retaining tail contains
$C_R$ and shows no such cusp, while uniTEMPO reproduces
both the cusp and the memoryless transition time across
the full range of $s$. The Born map fails qualitatively.

At strong dephasing the memory-retaining map develops
a cusp as well, slightly below $s=1$. The $C_I$
contribution common to both limits
is enhanced at large
$\xi$ (Supplemental Material).
The memory-retaining tail is therefore dominated by
$C_I$, and the two predictions approach one another,
except near $s=1$, where the suppression of $C_I$
makes the contribution from $C_R$ appreciable again.
In uniTEMPO the collapse occurs later than in both
limits for $s\gtrsim0.85$, suggesting a
super-memoryless regime in which the Khalfin
tail is suppressed beyond the memoryless prediction. The suppression is confirmed by the absolute singular
values: at $t=400$, the dominant singular value in
uniTEMPO is approximately $46\%$ and $68\%$ smaller
than the memoryless prediction for $\xi=1$ and $2$,
respectively (Supplemental Material).

In conclusion, the correspondence between
Nakajima--Zwanzig memory kernels and time-local
generators is many-to-one, leaving the leading
asymptotic dynamics undetermined by finite-order
perturbation theory. The Khalfin tail supplies the
missing information: uniTEMPO simulations favor
memoryless intermediate propagation but reveal a
super-memoryless regime at strong dephasing.
Future work could explore enhanced memory suppression
and memory-retaining propagation in non-Gaussian and
finite-size environments, as well as in optoelectronic
systems with singular band edges~\cite{Crespi2019}.

\begin{acknowledgments}
We acknowledge support from the David and Lucile Packard Foundation and thank Brendon W. Lovett, Jonathan Keeling, and Luke Smith for stimulating discussions.
\end{acknowledgments}

\textit{AI Use Disclosure.---} Claude Opus~5.5 and Claude
\mbox{Fable}~5.2 (Anthropic), used through Claude Code under the
authors' direction, assisted in developing simulation and plotting code
and in drafting and polishing the Supplemental Material. GPT-6.3 Astra
(OpenAI) assisted with mathematical derivations, coding, data analysis,
plotting, and manuscript preparation. In particular, under the authors'
direction, it assisted in carrying out the algebraic derivation of the
TCL-to-NZ correspondence and in identifying the memory-retaining kernel
used in the constructive proof of Theorem~\ref{thm:finite_order}. The
numerical results were benchmarked against an independent uniTEMPO
implementation~\cite{link2024open}. The authors independently verified
the derivations and constructions, checked the numerical results,
reviewed all AI-generated content, and take full responsibility for the
manuscript.

\bibliographystyle{apsrev4-2}
\bibliography{master1}

\newpage

\section*{End Matter}

\appendixhead{A}{Nonuniqueness of singular time-local continuation}An exact time-local generator need not fix the
continuation of the dynamics past a noninvertibility
point~\cite{Jagadish2023,Chruscinski2018,Settimo2026}.
The dynamical map determines the stationary memory kernel through
\begin{equation}
    \widehat{J}^S(z)=z\mathbf{1}-\mathcal L_0-\widehat{\Lambda}(z)^{-1},
\end{equation}
where the hat denotes the Laplace transform. The reverse correspondence need not be invertible. Suppose that $\Lambda_1(t)$ becomes noninvertible at $t=t_*$, and consider the continuation
\begin{equation}
    \Lambda_2(t)=
    \begin{cases}
        \Lambda_1(t), & t\leq t_*,\\
        \Lambda_1(t)R, & t>t_*,
    \end{cases}
\end{equation}
where $R$ is a constant invertible superoperator. On intervals of invertibility, $\dot{\Lambda}_2\Lambda_2^{-1}=\dot{\Lambda}_1\Lambda_1^{-1}$. Continuity at $t_*$ requires only $\Lambda_1(t_*)(R-\mathbf{1})=0$, i.e., $\operatorname{im}(R-\mathbf{1})\subseteq\ker\Lambda_1(t_*)$, which admits infinitely many choices of $R$. Thus an exact singular time-local generator need not determine subsequent dynamics. The theorem below is independent of this construction.

\appendixhead{B}{Nonuniqueness of the leading Khalfin tail}NZ--TCL equivalence before noninvertibility requires independent asymptotic time dependences to match order by order, but finite-order matching remains many-to-one.

\begin{theorem}[Finite-order nonuniqueness of perturbative resummation]
\label{thm:finite_order}
For any finite perturbative order $2k$, there exist memory kernels that generate identical TCL and Dyson expansions through $O(\lambda^{2k})$, yet yield leading Khalfin tails that differ at leading order in the coupling.
\end{theorem}

\begin{proof}[Proof of Theorem~\ref{thm:finite_order}]
For the unbiased SBM at zero temperature, consider the family of intermediate population propagators
\begin{equation}
    G_{P,W,k}(\tau)=E_P(\tau)+(1-W)(F_0-\Pi_0)(1-e^{-\gamma\tau})^k,
    \label{eq:generalized_interpolation}
\end{equation}
with $\gamma=O(\lambda^2)>0$ and $k\geq2$; $k=2$ recovers Eq.~\eqref{eq:interpolated_propagator}. At fixed $\tau$,
\begin{equation}
    (1-e^{-\gamma\tau})^k=(\gamma\tau)^k+O(\lambda^{2k+2}),
\end{equation}
so, since the BCF is of second order, $W$ first enters the memory kernel at $O(\lambda^{2k+2})$. The triangular NZ-to-Dyson conversion and $\dot\Lambda\Lambda^{-1}$ therefore make both expansions independent of $W$ through $O(\lambda^{2k})$. At fixed nonzero coupling, however,
\begin{equation}
    G_{P,W,k}(\infty)=\Pi_0+(1-W)(F_0-\Pi_0),
\end{equation}
independently of $k$, and the leading Khalfin map, Eq.~\eqref{eq:SBM_Khalfin}, depends on $W$ at leading order in the coupling.
\end{proof}

The second term in Eq.~\eqref{eq:generalized_interpolation} is a \emph{Khalfin selector}: raising its perturbative order leaves its leading asymptotic contribution unchanged. Hence no finite-order matching, including subleading or nonresonant terms, eliminates resummation freedom.

Resummation freedom reflects the noncommutativity of the weak-coupling and long-time limits,
\begin{align}
    \lim_{\lambda\to0^+}\lim_{\tau\to\infty}(1-e^{-\gamma\tau})^k&=1,\\
    \lim_{\tau\to\infty}\lim_{\lambda\to0^+}(1-e^{-\gamma\tau})^k&=0,
\end{align}
and is therefore not specific to the time-local expansion.

\begin{figure}[t]
    \centering
    \includegraphics[width=0.9\columnwidth]{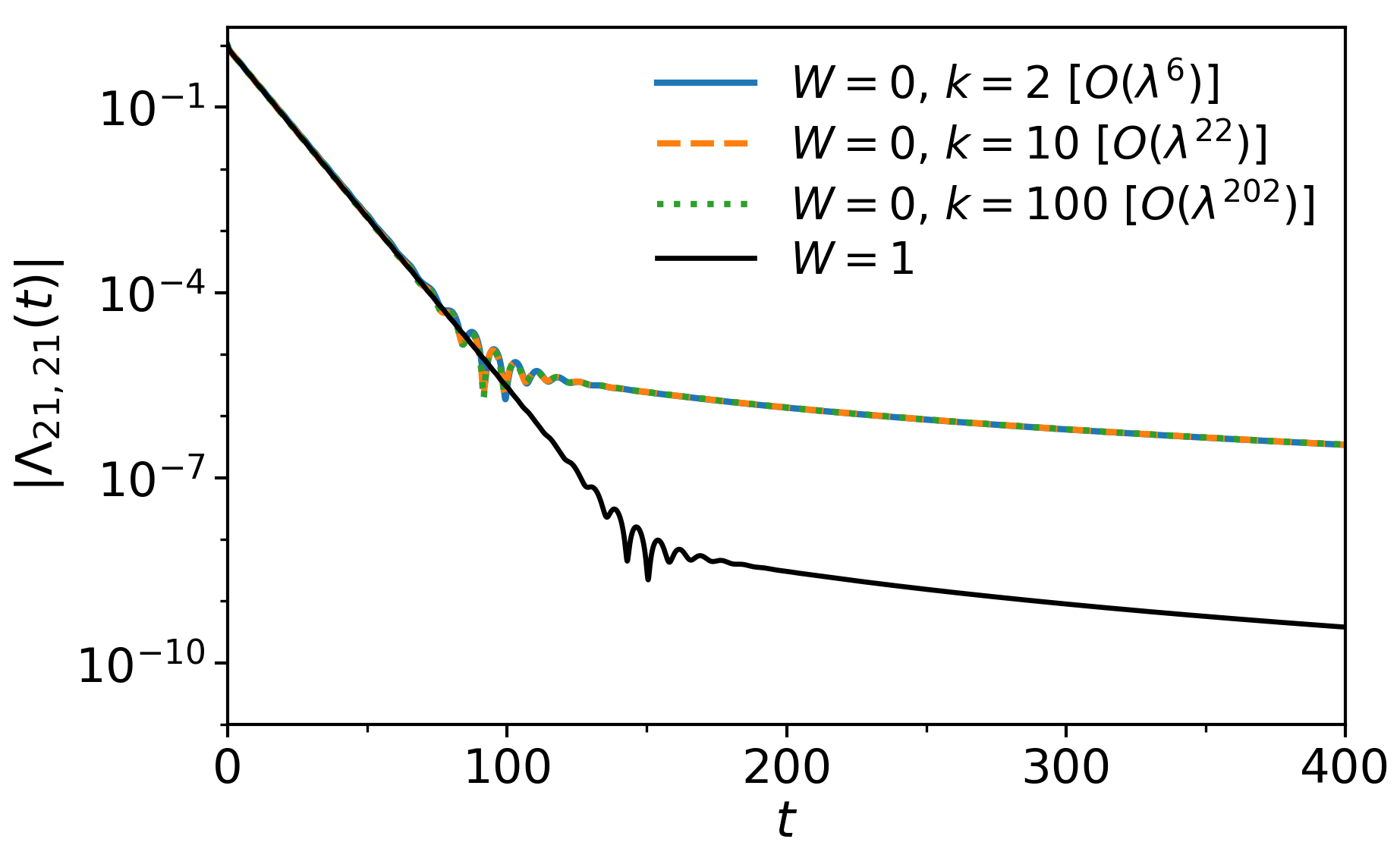}
    \caption{Khalfin selector, Eq.~\eqref{eq:generalized_interpolation}, in the Ohmic SBM ($\xi=0$, $s=1$; coupling and other parameters as in Fig.~\ref{fig:khalfin}): $|\Lambda_{21,21}(t)|$ of the full NZ solutions for $W=0$ with $k=2$, $10$, and $100$, and for $W=1$. The three $W=0$ curves coincide at late times and decay as $t^{-2}$; the $W=1$ curve decays as $t^{-3}$.}
    \label{fig:selector}
\end{figure}

Figure~\ref{fig:selector} illustrates the theorem in the Ohmic SBM: raising the order of the Khalfin selector from $k=2$ to $k=10$ and $k=100$, so that $W$ first enters the memory kernel at $O(\lambda^{22})$ and $O(\lambda^{202})$, leaves the late-time dynamics unchanged. The memory-retaining tail remains governed by $C_R\propto t^{-2}$, whereas the memoryless tail is governed by $C_I$, which at $s=1$ decays as $t^{-3}$. Even a modification at $O(\lambda^{202})$ thus changes the leading Khalfin power law.

The selector switches on at $\tau\simeq\ln k/\gamma$ ($\tau\simeq16$ for $k=100$), before the Khalfin transition at $t\gtrsim100$. Short-time perturbation probes $\tau\ll1/\gamma$, whereas the Khalfin tail probes lags $\tau\simeq t\to\infty$, where the selector approaches unity.

The construction establishes finite-order noninjectivity without characterizing every admissible kernel.

Further input can eliminate resummation freedom, as in the
zero-temperature rotating-wave approximation, whose exact map
remains invertible and whose Khalfin tail takes the $W=0$ form
of the global survival amplitude~\cite{VacchiniBreuer2010,
zhang2012general,Crespi2019}, and quadratic (Gaussian)
system--bath Hamiltonians, for which exact master equations
are available~\cite{HuPazZhang1992,AbbruzzoGiovannettiCavinaPRL2025}.
Additional approximations can also act as selectors. Examples include the neglect of interblip
correlations in Refs.~\cite{Chakravarty1984,Leggett1987}
and the restriction to embeddable terms in
Ref.~\cite{Davidovic2026}, both of which yield, to leading
order in the system--bath coupling, an algebraic tail
dominated by $C_R(t)$ in the Ohmic case.
Conversely, for the Ohmic spectral density with a
Lorentzian cutoff employed in Ref.~\cite{Lindner},
$C_I(t)$ decays exponentially. The memoryless limit
therefore predicts no algebraic Khalfin tail at leading
order, consistent with the absence of an undamped
power-law contribution in their resummation.
uniTEMPO confirms this absence for a Drude--Lorentz bath
(Supplemental Material).

\textit{Complete positivity.---} An instantaneous correction to the generator restoring
mean-force Gibbs consistency restores complete
positivity of all resolvent maps in
Fig.~\ref{fig:projectivity}, apart from a small initial
negativity confined to $t\lesssim1.4$ and, for the Born
map at $\xi\leq0.1$, a violation at $2\lesssim t\lesssim12$
that is present without the correction as well
(see Sec.~S\,VI\,C of the Supplemental Material).

Complete positivity of the intermediate propagator
is neither required nor sufficient to ensure complete
positivity of the reduced dynamical map. Imposing it
nonetheless does not eliminate resummation freedom. For the unbiased SBM at zero temperature, $F_0-\Pi_0=(P-\Pi_0)/2$, and
\begin{equation}
    G_{P,W,k}(\tau)=\Pi_0+f_{W,k}(\tau)(P-\Pi_0),
\end{equation}
with
\begin{equation}
    f_{W,k}(\tau)=e^{-\gamma\tau}+\frac{1-W}{2}(1-e^{-\gamma\tau})^k.
\end{equation}
Since the squared modulus of the Davies coherence
amplitude is $e^{-\gamma\tau}$, complete positivity
is equivalent to $e^{-\gamma\tau}\leq f_{W,k}(\tau)\leq1$,
which holds for all $\tau\geq0$ if and only if
$-1\leq W\leq1$. Complete positivity thus holds
throughout the interpolation interval $0\leq W\leq1$
and does not eliminate resummation freedom, consistent
with the nonuniqueness of completely positive
resummations discussed in Ref.~\cite{Kaplanek2026}.

\appendixhead{C}{Scope of late-time matching}Rather than selecting diagrams by topology, as in self-consistent diagrammatic resummations~\cite{Scarlatella2024,Jankovic2024}, we identify the leading late-time structures of the microscopic perturbative expansion and require the memory kernel to reproduce each of them; no physical ansatz is imposed. Self-consistent resummations impose an additional constraint by identifying the intermediate propagator with the reduced dynamical map, so that equilibration of the reduced dynamics implies equilibration during intermediate propagation. This identification is not a consequence of late-time matching.

Resummation freedom does not contradict the continuity of the reduced dynamical map with respect to the BCF~\cite{Mascherpa2017,LiuLu2025}: continuity on finite time intervals does not imply uniform control of the asymptotic dynamics. The ambiguity concerns the reconstruction of the long-time dynamics from finite-order perturbative information, not the uniqueness of the exact microscopic dynamics.

\appendixhead{D}{Experimental determination of the scattering parameter $W$}The Khalfin transition has been observed in luminescence~\cite{Rothe2006}
and photonic lattices~\cite{Crespi2019}. Both probe populations. At
leading order in the coupling, the Khalfin map acts within the coherence
sector; in the rotating-wave regime, the excited population equals the
squared coherence amplitude, so its tail takes the fourth-order, $W=0$
form $|C(t)|^2/16\Delta^4$. Determining $W$ therefore requires coherence
measurements with counter-rotating coupling.

For a harmonic bath at fixed spectral density, temperature changes
the real but not the imaginary part of the BCF. Thus, temperature-dependent
measurements of the Khalfin coherence tail can discriminate
between memory-retaining and memoryless intermediate
propagation even without phase-sensitive detection.

For the unbiased SBM, the squared magnitude of the
leading Khalfin coherence contribution is
\begin{equation}
|\Lambda_{21,21}^{\rm Kh}(t)|^2
=
\frac{(1-W)^2C_R^2(t)+z_\beta^2(1+W)^2C_I^2(t)}
{16\Delta^4},
\end{equation}
where $z_\beta=\tanh(\beta\Delta/2)$. The factor $1/4$ relative
to the square of Eq.~\eqref{eq:SBM_Khalfin} arises from the
transformation from the $(\sigma_x,\sigma_y)$ basis to the
coherence element $\rho_{21}$.

After separating the exponential contribution,
a simultaneous fit of the measured squared coherence
magnitudes at several temperatures to
$aC_R^2(t)+bz_\beta^2C_I^2(t)$ yields
\begin{equation}
W=\frac{\sqrt{b}-\sqrt{a}}
        {\sqrt{b}+\sqrt{a}},
\end{equation}
assuming a common intensity calibration, temperature-independent
$W$, and $-1\leq W\leq1$.
For $\beta\Delta\gg1$, the memoryless limit is essentially
temperature independent, providing a particularly simple
experimental signature.
An experimental determination of $W$ would require
access to the reduced coherence dynamics beyond the
rotating-wave approximation. Photonic platforms
such as Ref.~\cite{Crespi2019} provide a possible
starting point, although a detailed measurement
protocol remains to be developed.

\clearpage
\onecolumngrid
\begin{center}
{\large\bfseries Supplemental Material for:\\[2pt] Resummation Freedom and Memory in Open Quantum Systems\par}
\vspace{8pt}
Sirui Chen, Jiahao Chen, and Dragomir Davidovi\'c\par
\vspace{3pt}
{\itshape School of Physics, Georgia Institute of Technology, Atlanta, Georgia 30332, USA\par}
\end{center}
\vspace{8pt}
\twocolumngrid
\setcounter{equation}{0}\setcounter{figure}{0}\setcounter{table}{0}\setcounter{section}{0}
\renewcommand{\theequation}{S\arabic{equation}}\renewcommand{\theHequation}{S\arabic{equation}}
\renewcommand{\thefigure}{S\arabic{figure}}\renewcommand{\theHfigure}{S\arabic{figure}}
\renewcommand{\thetable}{S\arabic{table}}\renewcommand{\theHtable}{S\arabic{table}}
\renewcommand{\theHsection}{S\arabic{section}}
\setcounter{secnumdepth}{3}
\let\addcontentsline\SMsavedaddcontentsline
\section*{Overview}

This Supplemental Material provides the derivations and
numerical details referred to in the main text.
Section~\ref{S:app:conventions} collects conventions and notation.
Section~\ref{S:app:kernel_derivative} proves
Theorem~\ref{thm:NZtoTCL} of the main text.
Section~\ref{S:app:resonant_matching} derives the resonant
derivatives of the microscopic TCL$_4$ generator and the
resulting late-time matching constraint on the intermediate
propagator.
Section~\ref{S:app:admissible_kernels} constructs the
memory-retaining and memoryless intermediate propagators.
Section~\ref{S:app:khalfin_maps} derives the corresponding
Khalfin maps from the low-frequency expansion of the
resolvent.
Section~\ref{S:app:thermo} examines thermodynamic consistency.
Section~\ref{S:app:numerics} describes the numerical methods,
and Sec.~\ref{S:app:results} presents supplementary numerical
results.
\tableofcontents

\section{Conventions and notation}
\label{S:app:conventions}

We use units with $\hbar=k_B=1$ and the notation of
the main text.

\paragraph{Superoperators.}
$\mathcal L_0=-\mathrm{i}[H_S,\cdot\,]$ and
$\mathcal H_0=\mathrm{i}\mathcal L_0=[H_S,\cdot\,]
=\sum_b bP_b$, where $P_b$ projects onto the operators
of Bohr frequency $b$; $P\equiv P_0$ and $Q=\mathbf 1-P$
are the population and coherence projections of the
nondegenerate $H_S$. For an operator $A$,
$A_LX=AX$ and $A_RX=XA$. In the energy eigenbasis,
$e_{xy}=|x\rangle\langle y|$, $p_n=|n\rangle\langle n|$,
$\omega_{xy}=E_x-E_y$, and
$\mathcal L_0e_{xy}=-\mathrm{i}\omega_{xy}e_{xy}$.

\paragraph{Memory kernels and time-local generators.}
The NZ equation, the self-energy $\Sigma_t(z)$, its
divided difference $\Sigma_t[b,c]$, and the kernel class
$J^S_G=\sum_\alpha\mathcal B_\alpha G\,\mathcal M_\alpha$
are defined in the main text. Subscripts on $D_n$ count
powers of the memory kernel,
$\dot\Lambda\Lambda^{-1}=\mathcal L_0+\epsilon D_1
+\epsilon^2D_2+O(\epsilon^3)$, with
$D_2=D_{\rm FD}+D_{\rm hist}$ and resonant part
$D_{\rm res}$. Superscripts on $D^{(2n)}$ denote the
microscopic TCL$_{2n}$ generator at order $\lambda^{2n}$.
$\mathcal D(t)=\sum_bP_bD^{(2)}(t)P_b$ is the secular
projection of the TCL$_2$ generator,
$\mathcal D_\infty=\lim_{t\to\infty}\mathcal D(t)$, and
$\mathcal D_{P(Q)}=P(Q)\,\mathcal D_\infty P(Q)$.
$\mathcal L_0+\mathcal D_\infty$ is the Davies generator,
with population propagator
$E_P(\tau)=e^{\mathcal D_P\tau}P$ and stationary
projector $\Pi_\beta X=\rho_\beta\Tr X$.

\paragraph{Bath correlation functions.}
$C_{\alpha,R}$ and $C_{\alpha,I}$ denote the real and
imaginary parts of $C_\alpha(\tau)$. We use the
finite-time one-sided transforms
\begin{align}
\Gamma^\alpha_\omega(t)
&=\int_0^t d\tau\,C_\alpha(\tau)e^{\mathrm{i}\omega\tau}
=J^\alpha_\omega(t)+\mathrm{i}S^\alpha_\omega(t),
\\
m_\alpha(\omega,t)
&=\int_0^t d\tau\,\tau\,C_\alpha(\tau)e^{\mathrm{i}\omega\tau}
=-\mathrm{i}\,\partial_\omega\Gamma^\alpha_\omega(t),
\end{align}
with $\Gamma^\alpha_\omega=\Gamma^\alpha_\omega(\infty)$;
primes on $\Gamma$, $J$, and $S$ denote frequency
derivatives. In Sec.~\ref{S:app:resonant_matching}, the
Greek indices $\alpha,\beta$ label baths; elsewhere
$\beta$ is the inverse temperature.

\paragraph{Spin--boson model.}
The unbiased model of Fig.~\ref{fig:khalfin} and
Eq.~\eqref{eq:SBM_Khalfin} of the main text is
$H_S=\Delta\sigma_z/2$, $A=\sigma_x/2$, with
$|1\rangle=|e\rangle$ the excited and $|2\rangle=|g\rangle$
the ground state; map elements are
$\Lambda_{ij,kl}=\langle i|\Lambda(|k\rangle\langle l|)|j\rangle$.
The biased model of Fig.~\ref{fig:projectivity} uses the
Leggett parametrization, a bias along the coupling at
fixed bath parameters,
\begin{equation}
H_S=\frac{\Delta}{2}(\sigma_z+\xi\sigma_x),\qquad
A=\frac{\sigma_x}{2}.
\label{S:eq:leggett_model}
\end{equation}
In the energy eigenbasis of $H_S$, with level splitting
$\Omega=\Delta\sqrt{1+\xi^2}$,
\begin{equation}
H_S=\frac{\Omega}{2}\sigma_z,\qquad
A=\frac{\sigma_x+\xi\sigma_z}{2\sqrt{1+\xi^2}},
\label{S:eq:energy_form}
\end{equation}
after a choice of phase of the excited state. The biased
model is therefore the energy-basis form
$H_S=\Omega\sigma_z/2$, $A=(\sigma_x+\xi\sigma_z)/2$ with
$\lambda^2$ replaced by $\lambda^2/(1+\xi^2)$; this form
is used in Secs.~\ref{S:app:resonant_matching}
and~\ref{S:app:khalfin_maps}. A fraction $\xi^2/(1+\xi^2)$
of the coupling commutes with $H_S$. The numerical
calculations use the unitarily equivalent orientation
$H_S=-(\Delta/2)(\sigma_z+\xi\sigma_x)$.

\paragraph{Spectral density.}
At zero temperature,
\begin{align}
J(\omega)&=2\pi\lambda^2\omega_c\left(\frac{\omega}{\omega_c}\right)^s
e^{-\omega/\omega_c},\\
C(t)&=\frac{1}{\pi}\int_0^\infty d\omega\,J(\omega)e^{-\mathrm{i}\omega t}
=\frac{2\lambda^2\omega_c^2\,\Gamma(s+1)}{(1+\mathrm{i}\omega_ct)^{s+1}},
\end{align}
where $\Gamma(s+1)$ is the Euler gamma function. At late
times $C(t)\simeq2\lambda^2\Gamma(s+1)\omega_c^{1-s}
e^{-\mathrm{i}\pi(s+1)/2}t^{-(s+1)}$, so that
$C_I(t)/C_R(t)\to\cot(\pi s/2)$, which vanishes at the
Ohmic point $s=1$.

\paragraph{Singular values.}
The Pauli transfer matrix of a map is
$\bar\Lambda_{ij}(t)=\tfrac12\Tr[\sigma_i\Lambda(t)\sigma_j]$,
$i,j=0,\dots,3$, with $\sigma_0=\mathbf 1$; trace
preservation implies $\bar\Lambda_{00}=1$ and $\bar\Lambda_{0j}=0$. The
singular values $\sigma_1\geq\sigma_2\geq\sigma_3$ of
Fig.~\ref{fig:projectivity} are those of the
traceless block $\bar\Lambda_{ij}$, $i,j=1,2,3$; they do not
depend on the basis.

\section{From memory kernels to time-local generators}
\label{S:app:kernel_derivative}
Here we prove Theorem~\ref{thm:NZtoTCL} of the
main text.

Set $\hbar=1$, write $e_{xy}=|x\rangle\langle y|$, and let
$\mathcal L_0 e_{xy}=-\mathrm{i}\omega_{xy}e_{xy}$, with
$\omega_{xy}=E_x-E_y$. For a mode $p=(n,m)$ put $\omega_p=\omega_{nm}$;
$P_b$ projects onto \emph{all} modes of frequency $b$. Consider the
homogeneous Nakajima--Zwanzig (NZ) equation
\begin{equation}
 \dot\Lambda(t)=\mathcal L_0\Lambda(t)+\epsilon\int_0^t
       J^{S}(t-s)\Lambda(s)\,\mathrm{d}s,\qquad \Lambda(0)=\mathbf{1} .
 \label{S:ftnz:nz}
\end{equation}
Here $J^{S}(x)$ is an ordinary, stationary Schr\"odinger-picture kernel,
locally integrable in its lag $x$. We take finitely many modes for
definiteness; the identities for each ordered path also hold for countably
many modes whenever the ordered products, sums, and integral exchanges
are justified, for example by boundedness and absolute convergence.
The formal counter $\epsilon$ counts powers of this kernel, not powers of
the microscopic interaction $\lambda$. Write $\dot\Lambda\Lambda^{-1}=\mathcal L_0+D(t)$ for the
time-convolutionless (TCL) generator. Its expansion
is formal; using the exact logarithmic derivative at time $t$ requires
that $\Lambda(t)$ be invertible.

\paragraph{Ordered iteration.}
The interaction-picture propagator $V(t)=e^{-t\mathcal L_0}\Lambda(t)$ obeys
\[
\dot V(t)=\epsilon\int_0^t J^{\mathrm I}(t,s)V(s)\,\mathrm{d}s,
\]
with
\begin{equation}
\begin{aligned}
 J^{\mathrm I}(t,s)&=e^{-t\mathcal L_0}J^{S}(t-s)e^{s\mathcal L_0},\\
 J^{\mathrm I}_{pq}(t,s)&=e^{\mathrm{i}(\omega_p-\omega_q)s}j_{pq}(t-s),
 &j_{pq}(x)&=e^{\mathrm{i}\omega_p x}J^{S}_{pq}(x).
\end{aligned}
\label{S:ftnz:pictures}
\end{equation}
We introduce the following auxiliary functions
and the Schr\"odinger-picture self-energy:
\begin{equation}
\begin{aligned}
 F_{pq}(z;t)&=\int_0^t e^{\mathrm{i}zx}j_{pq}(x)\,\mathrm{d}x,
 &\widetilde K_{pq}(t)&=F_{pq}(0;t),\\
 \Sigma_t(z)&=\int_0^t J^{S}(x)e^{\mathrm{i}zx}\,\mathrm{d}x,
 &\Sigma_{t,pq}(z)&=F_{pq}(z-\omega_p;t).
\end{aligned}
\label{S:ftnz:transforms}
\end{equation}
Write $\Delta F_{pq}(z;t,s)=F_{pq}(z;t)-F_{pq}(z;s)$ and
$\Delta\Sigma_{t,s}(z)=\Sigma_t(z)-\Sigma_s(z)$. The superscript $S$
on $\Sigma_t$ is suppressed throughout. With
$V=\mathbf{1}+\epsilon V_1+\epsilon^2V_2+\cdots$, the generator is
\begin{equation}
\begin{aligned}
 D(t)&=\epsilon D_1(t)+\epsilon^2D_2(t)+O(\epsilon^3),\\
 D_1(t)&=\int_0^t J^{S}(x)e^{-x\mathcal L_0}\,\mathrm{d}x
                 =\sum_b\Sigma_t(b)P_b .
\end{aligned}
\label{S:ftnz:linear}
\end{equation}

This is the linear term $D_1(t)$ of
Theorem~\ref{thm:NZtoTCL}.
The self-energy is evaluated at the Bohr frequency
of the input mode, with no restriction on the
output frequency.

The coefficient $D_2^{\mathrm I}$
of $\epsilon^2$ in $\dot V V^{-1}$ is a delayed difference:
\begin{equation}
\begin{aligned}
 D_2^{\mathrm I}(t)&=\dot V_2(t)-\dot V_1(t)V_1(t)\\
 &=\int_0^t J^{\mathrm I}(t,s)\bigl[V_1(s)-V_1(t)\bigr] \,\mathrm{d}s\\
 &=-\int_0^t\!\mathrm{d}s\int_s^t\!\mathrm{d}a\int_0^a\!\mathrm{d}h\,
                      J^{\mathrm I}(t,s)J^{\mathrm I}(a,h).
\end{aligned}
\label{S:ftnz:delayed}
\end{equation}
Indeed $\dot V_1(t)=\int_0^t J^{\mathrm I}(t,s)\,\mathrm{d}s$ and
$\dot V_2(t)=\int_0^t J^{\mathrm I}(t,s)V_1(s)\,\mathrm{d}s$.
The factor with first argument $t$ acts on the left. Returning to the
Schr\"odinger picture gives $D_2=e^{t\mathcal L_0}D_2^{\mathrm I}e^{-t\mathcal L_0}$.

\paragraph{Two integrations by parts.}
Fix an ordered triple $p,q,r$ and put $u=\omega_p-\omega_q$,
$v=\omega_q-\omega_r$. Let $(D_2)_{pqr}$ denote its contribution, so
$(D_2)_{pr}=\sum_q (D_2)_{pqr}$. Interchanging the time integrals defining
$I_{qr}(s):=(V_1)_{qr}(s)$, or evaluating $\dot V_1$ directly, gives
\begin{equation}
\begin{aligned}
 I_{qr}(s)&=\int_0^s e^{\mathrm{i}va}\widetilde K_{qr}(s-a)\,\mathrm{d}a,
 & I'_{qr}(s)&=e^{\mathrm{i}vs}F_{qr}(-v;s).
\end{aligned}
\label{S:ftnz:inner}
\end{equation}
For the first integration by parts differentiate the phase, without
first dividing by $v$:
\begin{equation}
\begin{aligned}
 \mathrm{i}v I_{qr}(s)
 &=\bigl[e^{\mathrm{i}va}\widetilde K_{qr}(s-a)\bigr]_{a=0}^{a=s}
       +\int_0^s e^{\mathrm{i}va}j_{qr}(s-a)\,\mathrm{d}a\\
 &=-\widetilde K_{qr}(s)+e^{\mathrm{i}vs}F_{qr}(-v;s).
\end{aligned}
\label{S:ftnz:first-parts}
\end{equation}
The upper endpoint vanishes because $\widetilde K_{qr}(0)=0$; the lower
contributes $-\widetilde K_{qr}(s)$ and cannot in general be dropped.
Subtracting the two endpoint identities gives
\begin{equation}
\begin{aligned}
 \mathrm{i}v\,[I_{qr}(t)-I_{qr}(s)]
 &=e^{\mathrm{i}vt}F_{qr}(-v;t)-e^{\mathrm{i}vs}F_{qr}(-v;s)\\
 &\quad-\Delta F_{qr}(0;t,s).
\end{aligned}
\label{S:ftnz:inner-endpoints}
\end{equation}
At $v=0$, \eqref{S:ftnz:inner} itself gives
$I_{qr}(s)=\int_0^s\widetilde K_{qr}(a)\,\mathrm{d}a$.

For fixed $t$ and fixed indices define
\begin{equation}
 \mathcal A(s)=\Delta F_{pq}(-u-v;t,t-s),\qquad
 \mathcal B(s)=e^{-\mathrm{i}vs}[I_{qr}(s)-I_{qr}(t)].
 \label{S:ftnz:factors}
\end{equation}
Then $\mathcal A'(s)=e^{-\mathrm{i}(u+v)(t-s)}j_{pq}(t-s)$. Removing
the exterior phase $e^{\mathrm{i}(u+v)t}$ in \eqref{S:ftnz:delayed} leaves
$(D_2)_{pqr}=\int_0^t\mathcal A'(s)\mathcal B(s)\,\mathrm{d}s$.
By \eqref{S:ftnz:inner} and \eqref{S:ftnz:inner-endpoints},
\begin{equation}
\begin{aligned}
 \mathcal B'(s)&=F_{qr}(-v;s)-\mathrm{i}v\mathcal B(s)\\
 &=e^{\mathrm{i}v(t-s)}F_{qr}(-v;t)-e^{-\mathrm{i}vs}\Delta F_{qr}(0;t,s).
\end{aligned}
\label{S:ftnz:derivative}
\end{equation}
A second integration by parts yields
\begin{equation}
 (D_2)_{pqr}(t)=\bigl[\mathcal A(s)\mathcal B(s)\bigr]_0^t
                -\int_0^t\mathcal A(s)\mathcal B'(s)\,\mathrm{d}s .
 \label{S:ftnz:second-parts}
\end{equation}
The factors at $s=0$ are $0$ and $-I_{qr}(t)$, and those at $s=t$
are $F_{pq}(-u-v;t)$ and $0$: both boundary products vanish. The
endpoint $F_{qr}(-v;t)$ inside \eqref{S:ftnz:derivative} survives, giving
\begin{equation}
\begin{aligned}
 (D_2)_{pqr}(t)
 ={}&\int_0^t\!\mathrm{d}\tau\,e^{-\mathrm{i}v\tau}
     \Delta F_{pq}(-u-v;t,t-\tau)\\
 &\times\Delta F_{qr}(0;t,\tau)+C_{pq}(u,v;t)F_{qr}(-v;t).
\end{aligned}
\label{S:ftnz:ordered}
\end{equation}
In the endpoint coefficient set $y=t-s$ and interchange the integrals on
$0\leq y\leq x\leq t$:
\begin{align}
 C_{pq}(u,v;t)
 &=-\int_0^t e^{\mathrm{i}vy}\Delta F_{pq}(-u-v;t,y)\,\mathrm{d}y \notag\\
 &=-\int_0^t e^{-\mathrm{i}(u+v)x}j_{pq}(x)
                    \left(\int_0^x e^{\mathrm{i}vy}\,\mathrm{d}y\right)\mathrm{d}x
                    \notag\\
 &=\begin{cases}
 \displaystyle\frac{F_{pq}(-u-v;t)-F_{pq}(-u;t)}{\mathrm{i}v},&v\ne0,\\[6pt]
 \displaystyle-\int_0^t x e^{-\mathrm{i}ux}j_{pq}(x)\,\mathrm{d}x
   =\mathrm{i}\,\partial_z F_{pq}(-u;t),&v=0 .
 \end{cases}
 \label{S:ftnz:endpoint}
\end{align}
Local integrability of the memory kernel
justifies both integrations by parts and the
interchanges of integration order. At
finite $t$ the transform is entire in its auxiliary frequency $z$:
$\partial_z F_{pq}(z;t)=\mathrm{i}\int_0^t x e^{\mathrm{i}zx}j_{pq}(x)\,\mathrm{d}x$.
Thus $v=0$ is a removable coincidence of the two arguments, not a
variation of $H_0$ or of any prefactor. The history integral in
\eqref{S:ftnz:ordered} remains at resonance.

\paragraph{Self-energy form.}
For frequencies $b,c$ write
\begin{equation}
 \Sigma_t[b,c]=\begin{cases}
 [\Sigma_t(b)-\Sigma_t(c)]/(b-c),&b\ne c,\\
 \Sigma'_t(b),&b=c,
 \end{cases}
 \label{S:ftnz:divdiff}
\end{equation}
where primes on frequency transforms always mean a frequency derivative
at fixed $t$. Write $D_2=D_{\rm hist}+D_{\rm FD}$ for the
two terms of \eqref{S:ftnz:ordered} summed over $q$. In components the
finite-difference term is
\begin{equation}
\begin{aligned}
 (D_{\rm FD})_{pr}
 ={}&\sum_{q:\,\omega_q\ne\omega_r}
 \frac{\Sigma_{t,pq}(\omega_r)-\Sigma_{t,pq}(\omega_q)}
      {\mathrm{i}(\omega_q-\omega_r)}\,\Sigma_{t,qr}(\omega_r)\\
 &+\mathrm{i}\sum_{q:\,\omega_q=\omega_r}
         \Sigma'_{t,pq}(\omega_r)\,\Sigma_{t,qr}(\omega_r).
\end{aligned}
\label{S:ftnz:fd-component}
\end{equation}
The complete result in each input sector is
\begin{equation}
\begin{aligned}
 D_{\rm hist}(t)P_b
 &=\sum_c\int_0^t\!\mathrm{d}\tau\, e^{-\mathrm{i}(c-b)\tau}
       \Delta\Sigma_{t,t-\tau}(b)P_c\,\Delta\Sigma_{t,\tau}(c)P_b,\\
 D_{\rm FD}(t)P_b
 &=\mathrm{i}\sum_c\Sigma_t[b,c]P_c\Sigma_t(b)P_b .
\end{aligned}
\label{S:ftnz:sectors}
\end{equation}
Summing over the input sectors $b$ gives
Eqs.~\eqref{eq:FD} and~\eqref{eq:history} of the
main text. The $c=b$ endpoint is
$\mathrm{i}\Sigma'_t(b)P_b\Sigma_t(b)P_b$; summing it
over $b$ gives the resonant contribution,
Eq.~\eqref{eq:NZresonant}.

In the bulk product the right transform is evaluated at $c=\omega_q$;
in the difference term the right transform is evaluated at $b=\omega_r$.
The sums run over distinct frequencies, not over chosen representatives
of their eigenspaces.  No secular projection, Davies limit, or long-time
approximation has been made; the output frequency is unrestricted.

There is an exact first-variation interpretation of the \emph{whole}
finite-difference term. Let
$\Sigma_t(\mathcal H)=\int_0^t J^{S}(x)e^{\mathrm{i}\mathcal Hx}\,\mathrm{d}x$
be the operator-valued extension of $\Sigma_t(z)$, with the
exponential on the right, so that
$D_1(t)=\Sigma_t(\mathcal H_0)$ with
$\mathcal H_0=\mathrm{i}\mathcal L_0=\sum_b bP_b$.

In the
Duhamel derivative the $c,b$ factor is
$\mathrm{i}\int_0^x e^{\mathrm{i}c(x-y)}e^{\mathrm{i}by}\,\mathrm{d}y
=(e^{\mathrm{i}bx}-e^{\mathrm{i}cx})/(b-c)$, with value
$\mathrm{i}x e^{\mathrm{i}bx}$ at coincidence. Hence
\begin{equation}
\begin{aligned}
 \mathrm{d}\Sigma_t(\mathcal H_0)[X]&=\sum_{b,c}\Sigma_t[b,c]P_c X P_b,\\
 D_{\rm FD}(t)&=\mathrm{d}\Sigma_t(\mathcal H_0)[\mathrm{i}D_1(t)].
\end{aligned}
\label{S:ftnz:variation}
\end{equation}
Restricting the variation to the secular projection
of $D_1(t)$ recovers the resonant frequency
variation stated in the Corollary of the main text.

This first variation reproduces the finite-difference
contribution exactly, but does not generate the
history contribution $D_{\rm hist}$.

\section{Resonant derivatives of TCL$_4$ and late-time matching}
\label{S:app:resonant_matching}

\subsection{Microscopic resonant derivatives of TCL$_4$}
\label{S:app:tcl4_resonant}

The finite-time TCL$_4$ generator for multiple
independent baths is given in Ref.~\cite{Crowder}.
Using Hermiticity preservation, we write
\begin{equation}
 D^{(4)}_{nm,ij}(t)
 =
 \delta D^{(4)}_{nm,ij}(t)
 +
 \delta D^{(4)*}_{mn,ji}(t),
\end{equation}
where
\begin{widetext}
\begin{equation}
\begin{aligned}
\delta D^{(4)}_{nm,ij}(t)
={}&
\delta_{jm}
\sum_{\alpha,\beta}\sum_{a,b,c}
\Big\{
 A^\alpha_{na}A^\beta_{ab}A^\alpha_{bc}A^\beta_{ci}
 \left[
 F^{\alpha\beta}_{cb,ci,ac}(t)
 -
 R^{\alpha\beta}_{cb,ab,bi}(t)
 \right]
\\
&\qquad
+
 A^\alpha_{na}A^\beta_{ab}A^\beta_{bc}A^\alpha_{ci}
 R^{\alpha\beta}_{ic,ab,bi}(t)
-
 A^\alpha_{na}A^\alpha_{ab}A^\beta_{bc}A^\beta_{ci}
 F^{\alpha\beta}_{ba,ci,ac}(t)
\Big\}
\\
&+
\sum_{\alpha,\beta}\sum_{a,b}
\Big\{
 A^\beta_{na}A^\alpha_{ab}A^\beta_{bi}A^\alpha_{jm}
 \left[
 R^{\alpha\beta}_{ba,na,ai}(t)
 -
 F^{\alpha\beta}_{ba,bi,nb}(t)
 \right]
\\
&\qquad
+
 A^\alpha_{na}A^\beta_{ab}A^\beta_{bi}A^\alpha_{jm}
 F^{\alpha\beta}_{an,bi,nb}(t)
-
 A^\beta_{na}A^\beta_{ab}A^\alpha_{bi}A^\alpha_{jm}
 R^{\alpha\beta}_{ib,na,ai}(t)
\\
&\qquad
+
 A^\alpha_{na}A^\alpha_{ab}A^\beta_{bi}A^\beta_{jm}
 \left[
 C^{\alpha\beta}_{ba,jm,ai}(t)
 +
 R^{\alpha\beta}_{ba,jm,ai}(t)
 \right]
\\
&\qquad
-
 A^\alpha_{na}A^\beta_{ab}A^\alpha_{bi}A^\beta_{jm}
 \left[
 C^{\alpha\beta}_{ib,jm,ai}(t)
 +
 R^{\alpha\beta}_{ib,jm,ai}(t)
 \right]
\\
&\qquad
-
 A^\alpha_{na}A^\beta_{ai}A^\beta_{jb}A^\alpha_{bm}
 \left[
 C^{\alpha\beta}_{an,jb,ni}(t)
 +
 R^{\alpha\beta}_{an,jb,ni}(t)
 \right]
\\
&\qquad
+
 A^\beta_{na}A^\alpha_{ai}A^\beta_{jb}A^\alpha_{bm}
 \left[
 C^{\alpha\beta}_{ia,jb,ni}(t)
 +
 R^{\alpha\beta}_{ia,jb,ni}(t)
 \right]
\Big\}.
\end{aligned}
\label{S:eq:TCL4_multibath}
\end{equation}
\end{widetext}
The paired energy indices denote the corresponding
Bohr frequencies, e.g.,
$F^{\alpha\beta}_{ab,cd,ef}
=F^{\alpha\beta}_{\omega_{ab}\omega_{cd}\omega_{ef}}$.
The three-frequency functions are
\begin{widetext}
\begin{subequations}
\label{S:eq:TCL4_spectral_functions}
\begin{align}
F^{\alpha\beta}_{\omega_1\omega_2\omega_3}(t)
={}&
-\int_0^t\mathrm{d}\tau\,
\Delta\Gamma^\alpha_{\omega_1}(t,\tau)
\Delta\Gamma^\beta_{-\omega_2}(t,t-\tau)
e^{-\mathrm{i}\Omega\tau}
+
\mathrm{i}\Gamma^\beta_{-\omega_2}(t)
\frac{
\Gamma^\alpha_{-\omega_2-\omega_3}(t)
-\Gamma^\alpha_{\omega_1}(t)
}{\Omega},
\label{S:eq:TCL4_F}
\\
C^{\alpha\beta}_{\omega_1\omega_2\omega_3}(t)
={}&
-\int_0^t\mathrm{d}\tau\,
\Delta\Gamma^\alpha_{\omega_1}(t,\tau)
\Delta\Gamma^{\beta*}_{\omega_2}(t,t-\tau)
e^{-\mathrm{i}\Omega\tau}
+
\mathrm{i}\Gamma^{\beta*}_{\omega_2}(t)
\frac{
\Gamma^\alpha_{-\omega_2-\omega_3}(t)
-\Gamma^\alpha_{\omega_1}(t)
}{\Omega},
\label{S:eq:TCL4_C}
\\
R^{\alpha\beta}_{\omega_1\omega_2\omega_3}(t)
={}&
-\int_0^t\mathrm{d}\tau\,
\Delta\Gamma^\alpha_{\omega_1}(t,\tau)
\Delta\Gamma^\beta_{\omega_2}(t,\tau)
e^{-\mathrm{i}\Omega\tau}
+
\mathrm{i}\Gamma^\beta_{\omega_2}(t)
\frac{
\Gamma^\alpha_{-\omega_2-\omega_3}(t)
-\Gamma^\alpha_{\omega_1}(t)
}{\Omega},
\label{S:eq:TCL4_R}
\end{align}
\end{subequations}
\end{widetext}
where
\begin{equation}
 \Omega=\omega_1+\omega_2+\omega_3,
\end{equation}
and
\begin{equation}
 \Delta\Gamma^\alpha_\omega(t,\tau)
 =
 \Gamma^\alpha_\omega(t)-\Gamma^\alpha_\omega(\tau).
\end{equation}
At resonance, $\Omega=0$, the divided differences
reduce to frequency derivatives,
\begin{equation}
 \lim_{\Omega\to0}
 \frac{
 \Gamma^\alpha_{-\omega_2-\omega_3}(t)
 -
 \Gamma^\alpha_{\omega_1}(t)
 }{\Omega}
 =
 -\partial_{\omega_1}\Gamma^\alpha_{\omega_1}(t).
 \label{S:eq:TCL4_resonant_limit}
\end{equation}

We revisit the asymptotic analysis of Appendix D
of Ref.~\cite{Crowder}, emphasizing the hierarchy
of secular enhancements relevant to resonant matching.
The integral contributions to $F$, $C$, and $R$,
hereafter referred to as crossing integrals,
vanish asymptotically for $F$ and $C$ and approach
a finite value for $R$.
The $\omega_1=\omega_2=\omega_3=0$ terms
make no contribution to the generator.

For a zero-temperature sub-Ohmic bath ($0<s<1$),
the hierarchy of time-dependent contributions is
summarized in Table~\ref{S:tab:secular_hierarchy}.

\begin{table}[ht]
\caption{Hierarchy of late-time contributions to the
TCL$_2$ and TCL$_4$ generators at zero temperature
for $0<s<1$. Oscillatory factors are omitted.
The integral contributions include both inherited
second-order time dependences and distinct
subleading secular contributions.}
\label{S:tab:secular_hierarchy}
\begin{ruledtabular}
\begin{tabular}{lc}
Contribution & Time dependence \\
\hline
TCL$_2$, nonzero frequency
& $\lambda^2 t^{-1-s}$ \\
TCL$_2$, zero frequency
& $\lambda^2 t^{-s}$ \\
\hline
TCL$_4$, inherited time dependence
& $\lambda^4 t^{-1-s},\;\lambda^4 t^{-s}$ \\
TCL$_4$, crossing integral
& $\lambda^4 t^{-2s}$ \\
TCL$_4$, resonant derivative ($\omega\ne0$)
& $\lambda^4 t^{-s}$ \\
TCL$_4$, resonant derivative ($\omega=0$)
& $\lambda^4 t^{1-s}$ \\
\end{tabular}
\end{ruledtabular}
\end{table}

The inherited time dependences are suppressed by
an additional factor of $\lambda^2$ relative to
their second-order counterparts.
The distinct $t^{-2s}$ contribution exhibits a
secular enhancement by a factor of $t^{1-s}$
relative to the second-order relaxation contribution.
This is weaker than the linear enhancement
associated with the resonant frequency derivatives.
The crossing integrals are therefore secularly
subleading and need not be included in the
leading resonant matching. Their stationary
contributions may instead be incorporated into
the memory kernel through an instantaneous correction.

The infrared divergence identified in
Ref.~\cite{Crowder} falls into the category of
zero-frequency resonant derivatives of TCL$_4$.
The resummation developed in Ref.~\cite{Davidovic2026}
was restricted to resonant derivatives embeddable
into TCL$_2$ and therefore excluded this divergence.
This restriction no longer applies in the present
formulation, which includes all resonant derivatives,
both embeddable and nonembeddable.

\subsection{NZ-TCL resonant matching}
\label{S:app:resonant_derivatives}

We now combine the explicit resonant derivatives of
the microscopic TCL$_4$ generator into a superoperator
expression suitable for establishing the constraint
on the intermediate propagator.

Let
$\omega_{ij}=E_i-E_j$,
$\mathcal L_0 e_{ij}=-\mathrm{i}\omega_{ij}e_{ij}$,
and recall that
\begin{align}
\mathcal B_\alpha
&=A_{\alpha,R}-A_{\alpha,L},\\
\mathcal M_\alpha(\tau)
&=C_\alpha(\tau)A_{\alpha,L}
-C_\alpha^*(\tau)A_{\alpha,R}.
\end{align}
We consider Schr\"odinger-picture memory kernels
of the form
\begin{equation}
    J^S_G(\tau)
    =\sum_\alpha
    \mathcal B_\alpha G(\tau)\mathcal M_\alpha(\tau).
    \label{S:eq:resonant_memory_kernel}
\end{equation}
In the Born approximation, $G(\tau)=G_0(\tau)
=e^{\mathcal L_0\tau}$. Here, we constrain the
intermediate propagator by matching the leading
microscopic resonant derivatives.

We introduce the first moment of the BCF,
\begin{equation}
m_\alpha(\omega,t)
=
-\mathrm{i}\Gamma^{\alpha\prime}_\omega(t)
=
\int_0^t d\tau\,\tau C_\alpha(\tau)
e^{\mathrm{i}\omega\tau}.
\end{equation}
At resonance, $w+v+u=0$, the explicit
divided-difference contributions to
$(F,C,R)^{\alpha\beta}_{w,v,u}$ are, respectively,
\begin{equation}
m_\alpha(w,t)
\left(
\Gamma^\beta_{-v}(t),\,
\Gamma^{\beta*}_v(t),\,
\Gamma^\beta_v(t)
\right).
\end{equation}
Only these contributions are retained in the
following derivation. There is no restriction
on the output Bohr frequency.

Define the lowering-frequency components of the
coupling operators,
\begin{equation}
L_{\beta v}
=
\sum_{E_i-E_k=v}p_k A_\beta p_i,
\qquad
K_{\beta v}=L_{\beta v}^\dagger L_{\beta v},
\end{equation}
where $p_i=|i\rangle\langle i|$, and introduce the
first-moment operator
\begin{equation}
H_\alpha(t)
=
\sum_w m_\alpha(w,t)L_{\alpha w}.
\end{equation}

Table~\ref{S:tab:microscopic_resonant_products}
lists the resonant contributions extracted from
Eq.~\eqref{S:eq:TCL4_multibath} before Hermitian
completion. For compactness, within the table
we abbreviate
\begin{equation}
\begin{gathered}
A=A_\alpha,\qquad H=H_\alpha(t),\\
L=L_{\beta v},\qquad K=L^\dagger L,\\
g=\Gamma^\beta_v(t),\qquad j=2\operatorname{Re}g.
\end{gathered}
\end{equation}
Summation over $\alpha,\beta,v$ is implicit.

\begin{table*}[t]
\caption{Reduction of the explicit resonant derivatives
of the microscopic TCL$_4$ generator to operator
products acting on an arbitrary system operator $X$.
The microscopic terms refer to
Eq.~\eqref{S:eq:TCL4_multibath}.}
\label{S:tab:microscopic_resonant_products}
\begin{ruledtabular}
\begin{tabular}{lll}
Microscopic terms
& Extracted operator products
& Resonance condition or outer vertex
\\
\hline
$F_{cb,ci,ac}-R_{cb,ab,bi}$
& $0$
& $E_a+E_c=E_b+E_i$
\\
$+R_{ic,ab,bi}$
& $+gAKHX$
& $a=c$
\\
$-F_{ba,ci,ac}$
& $-gAHKX$
& $b=i$
\\
$R_{ba,na,ai}-F_{ba,bi,nb}$
& $0$
& $E_b+E_n=E_a+E_i$
\\
$+F_{an,bi,nb}$
& $+gHKXA$
& $a=i$
\\
$-R_{ib,na,ai}$
& $-gKHXA$
& $b=n$
\\
First two $C+R$ terms
& $+jAHLXL^\dagger-jALHXL^\dagger$
& Left
\\
Last two $C+R$ terms
& $-jHLXL^\dagger A+jLHXL^\dagger A$
& Right
\\
\end{tabular}
\end{ruledtabular}
\end{table*}

For the first and fourth rows of
Table~\ref{S:tab:microscopic_resonant_products},
the resonance conditions imply
$\omega_{ic}=\omega_{ab}$ and
$\omega_{na}=\omega_{ib}$, respectively.
Both the first moment and its multiplying spectral
function therefore agree within each cancelling pair.

For the first two $C+R$ terms, the resonance
conditions are
$\omega_{ib}=\omega_{jm}$ and
$\omega_{ba}=\omega_{jm}$, respectively.
For the last two, they are
$\omega_{ia}=\omega_{jb}$ and
$\omega_{an}=\omega_{jb}$.
These conditions impose equality of the transition
frequencies entering $LXL^\dagger$, including
distinct transitions with the same Bohr frequency.
For example, the first operator product of the
penultimate row contains
\begin{equation}
A_{na}H_{ab}L_{bi}X_{ij}L^\dagger_{jm},
\end{equation}
where
$H_{ab}=m_\alpha(\omega_{ba},t)A^\alpha_{ab}$.
The equalities between energy-level indices in the
loss terms require only nondegeneracy of the system
energy levels, not of the Bohr frequencies.

Independently, projecting the second-order generator
onto equal input and output Bohr-frequency sectors
gives
\begin{equation}
\mathcal D(t)
=
\sum_b P_bD^{(2)}(t)P_b,
\end{equation}
or, explicitly,
\begin{align}
\mathcal D(t)X
={}&
\sum_{\beta,v}
\Big[
2J^\beta_v(t)L_{\beta v}XL_{\beta v}^\dagger
\notag\\
&-
\Gamma^\beta_v(t)K_{\beta v}X
-
\Gamma^{\beta*}_v(t)XK_{\beta v}
\Big].
\label{S:eq:secular_TCL2_explicit}
\end{align}
The gain terms (first line) pair transitions with
equal Bohr frequencies, while the loss terms
(second line) leave one matrix-unit index unchanged.

The sum of the operator products in
Table~\ref{S:tab:microscopic_resonant_products}
can now be written as
\begin{equation}
\sum_\alpha
\mathcal B_\alpha
[\mathcal D(t),H_{\alpha,L}(t)]X,
\end{equation}
since
\begin{align}
[\mathcal D(t),H_{\alpha,L}(t)]X
=
\sum_{\beta,v}
\Big(
j[L,H]XL^\dagger
-g[K,H]X
\Big).
\end{align}

Hermitian completion transforms a superoperator
$S$ into $(S(X^\dagger))^\dagger$.
Under this transformation,
$\mathcal B_\alpha$ changes sign and
$H_{\alpha,L}$ becomes $(H_\alpha^\dagger)_R$.
Thus, the complete explicit resonant contribution is
\begin{equation}
D_{\rm res}^{(4)}(t)
=
\sum_\alpha
\mathcal B_\alpha
\left[
\mathcal D(t),
H_{\alpha,L}(t)-(H_\alpha^\dagger(t))_R
\right].
\end{equation}

Using $[\mathcal D(t),\mathcal L_0]=0$ and
\begin{align}
&\int_0^t d\tau\,\tau\,
e^{\mathcal L_0\tau}
\mathcal M_\alpha(\tau)
e^{-\mathcal L_0\tau}
\notag\\
&\qquad=
H_{\alpha,L}(t)-(H_\alpha^\dagger(t))_R,
\end{align}
we obtain the central identity,
Eq.~\eqref{eq:microscopic_resonant_derivatives} of the main text,
\begin{equation}
\boxed{
\begin{aligned}
D_{\rm res}^{(4)}(t)
={}&
\sum_\alpha\int_0^t d\tau\,\tau\,
\mathcal B_\alpha e^{\mathcal L_0\tau}
\\
&\times
[\mathcal D(t),\mathcal M_\alpha(\tau)]
e^{-\mathcal L_0\tau}.
\end{aligned}
}
\label{S:eq:microscopic_resonant_commutator}
\end{equation}

For $w=v=0$, the operators
$L_{\alpha 0}$, $L_{\beta 0}$, and $K_{\beta 0}$
are diagonal. Their commutators vanish for each ordered bath pair,
thereby recovering the cancellation of the
$\omega_1=\omega_2=\omega_3=0$ contributions
noted above.

\paragraph{Infrared divergence in the spin--boson model.}

Consider the biased spin--boson model in the energy-basis
form of Sec.~\ref{S:app:conventions} (with
$\lambda^2\to\lambda^2/(1+\xi^2)$),
\begin{equation}
H_S=\frac{\Omega}{2}\sigma_z,
\qquad
A=\frac{\sigma_x+\xi\sigma_z}{2}.
\end{equation}
The zero-frequency first-moment operator is
\begin{equation}
H=m(0,t)A_0,
\end{equation}
where $A_0$ is the diagonal part of $A$.
Since the loss operators commute with $A_0$,
only population transfer contributes to the
zero-frequency resonant derivative. Acting on
a population $p_i$, it gives
\begin{align}
D_{w=0}^{(4)}(t)p_i
={}&
-2\mathrm{i}J'_0(t)
\sum_{k\ne i}
2J_{\omega_{ik}}(t)|A_{ki}|^2
\notag\\
&\times
(A_{ii}-A_{kk})[p_k,A].
\end{align}
In particular,
\begin{align}
D^{(4)}_{eg,ee}(t)\big|_{w=0}
&=
\frac{\mathrm{i}\xi}{2}
J'_0(t)J_{\Omega}(t),
\\
D^{(4)}_{eg,gg}(t)\big|_{w=0}
&=
\frac{\mathrm{i}\xi}{2}
J'_0(t)J_{-\Omega}(t).
\end{align}
The conjugate matrix elements follow from
Hermiticity preservation.

For $0<s<1$,
\begin{equation}
J'_0(t)
=
-\int_0^t d\tau\,\tau\,\operatorname{Im}C(\tau)
\sim t^{1-s},
\end{equation}
valid at any temperature, since 
$\operatorname{Im}C(\tau)$ is temperature independent.

We thus recover the nonembeddable infrared divergence
identified in Ref.~\cite{Crowder}.
For the unbiased spin--boson model, $\xi=0$,
this contribution vanishes identically.

\subsection{Matching to the intermediate propagator}

Equation~\eqref{S:eq:microscopic_resonant_commutator}
provides the microscopic basis for the resonant
matching constraint on the intermediate propagator.
The two terms of the commutator arise,
respectively, from the dressing of the
intermediate propagator and the resonant
contribution to the NZ-to-TCL conversion.

For intermediate propagators satisfying
\begin{align}
[G(\tau),\mathcal L_0]&=0,
\label{S:eq:intermediate_commutation}\\
G(\tau)
&=
e^{\mathcal L_0\tau}
\left[
\mathbf{1}+\tau\mathcal D_\infty
+O(\lambda^4)
\right]
\label{S:eq:intermediate_expansion}
\end{align}
at fixed $\tau$, the resulting fourth-order
resonant contribution is
\begin{align}
D_{G,\rm res}^{(4)}(t)
={}&
\sum_\alpha\int_0^t d\tau\,\tau\,
\mathcal B_\alpha e^{\mathcal L_0\tau}
\notag\\
&\times
\left[
\mathcal D_\infty\mathcal M_\alpha(\tau)
-\mathcal M_\alpha(\tau)\mathcal D(t)
\right]
e^{-\mathcal L_0\tau}.
\end{align}
The microscopic resonant contribution minus
the corresponding NZ-generated contribution is
therefore
\begin{align}
\delta D_{\rm res}^{(4)}(t)
={}&
\sum_\alpha\int_0^t d\tau\,\tau\,
\mathcal B_\alpha e^{\mathcal L_0\tau}
\notag\\
&\times
[\mathcal D(t)-\mathcal D_\infty]
\mathcal M_\alpha(\tau)e^{-\mathcal L_0\tau}.
\label{S:eq:microscopic_matching_remainder}
\end{align} 

\paragraph{Asymptotic accuracy of resonant matching.}

At zero temperature, combining the convergence
of $\mathcal D(t)$ toward $\mathcal D_\infty$
with the asymptotic scaling of the first moments
of the BCF gives
\begin{equation}
\|\delta D_{\rm res}^{(4)}(t)\|
=
\begin{cases}
O(t^{-s}+t^{1-2s}), & 0<s<1,\\
O(t^{-1}\log t), & s=1,\\
O(t^{-s}), & s>1.
\end{cases}
\label{S:eq:matching_remainder_scaling}
\end{equation}

Although the remainder may diverge for $0<s<1/2$,
its relative magnitude with respect to a surviving
infrared divergence of order $t^{1-s}$ vanishes
as $O(t^{-s})$. Thus, resonant matching remains
asymptotically accurate throughout the infrared-divergent
sub-Ohmic regime.

In the absence of diagonal coupling, the remainder
instead vanishes as $O(t^{-1-s})$ for all $s>0$,
so that asymptotic matching also holds for
resonant contributions approaching finite
nonzero limits.

At finite temperature, analogous estimates follow
from the actual asymptotic decay of the BCF.
For thermal sub-Ohmic baths with nonvanishing
diagonal coupling, however, the infrared divergence
already appears at second order, preventing the
existence of a finite $\mathcal D_\infty$ and
requiring separate consideration.

\section{Admissible memory kernels}
\label{S:app:admissible_kernels}

We now explore the range of memory kernels consistent
with the constraints in
Eqs.~\eqref{S:eq:intermediate_commutation}
and~\eqref{S:eq:intermediate_expansion}.

\subsection{Memory-retaining Khalfin map}

Let $p$ and $r$ denote the composite indices of the
input and intermediate matrix elements, respectively,
and let $d_p$ and $d_r$ denote the corresponding
diagonal elements of the secular generator $\mathcal D(t)$.
In Eq.~\eqref{S:eq:microscopic_resonant_commutator},
the diagonal part of $\mathcal D(t)$ multiplies
the first BCF moment by $d_r-d_p$, corresponding to
a shift of the frequency by
\begin{equation}
-\mathrm{i}(d_r-d_p).
\end{equation}
These contributions are therefore embeddable into
TCL$_2$ through scalar frequency shifts.

By contrast, the off-diagonal elements of a secular
block couple distinct density matrix elements and
therefore generate resonant derivatives that cannot
be embedded into TCL$_2$ through scalar frequency
shifts.
Equation~\eqref{S:eq:microscopic_resonant_commutator}
incorporates both embeddable and nonembeddable
resonant derivatives on equal footing, whereas the
nonperturbative resummation developed in
Refs.~\cite{Lampert2025,Davidovic2026} was restricted to the former.

The embeddable resonant derivatives describe the
dressing of individual density matrix elements,
whereas the nonembeddable derivatives account for
amplitude transfers between them.
In the population sector, these two contributions
are intrinsically linked by trace preservation.
A resummation restricted to embeddable derivatives
must therefore be supplemented by a mechanism
that restores trace preservation.

We now construct a trace-preserving completion
of the nonperturbative resummation developed in
Refs.~\cite{Davidovic2026,Lampert2025}, first
considering zero temperature.

Let $\mathcal D_P=P\mathcal D_\infty P$ be the
secular population generator and
$E_P(\tau)=e^{\tau\mathcal D_P}P$ the corresponding
Davies propagator.
Retaining only the diagonal elements of $\mathcal D_P$
gives the population survival propagator
\begin{equation}
    S_P(\tau)p_n=e^{-\gamma_n\tau}p_n,
\end{equation}
where $p_n=|n\rangle\langle n|$ and $\gamma_n$
is the total escape rate from state $n$. 
At zero temperature, assuming that all excited
states can decay, its asymptotic limit is
\begin{equation}
    S_P(\infty)p_n=\delta_{n0}p_0.
\end{equation}
Trace preservation can be restored by transferring
the missing population into the identity operator,
yielding the asymptotic propagator
\begin{equation}
    F_0 p_n
    =\delta_{n0}p_0
    +(1-\delta_{n0})\frac{\mathbf{1}}{N},
    \label{S:eq:coherent_intermediary}
\end{equation}
where $N$ is the system dimension.
This completion introduces no additional contribution
to the memory kernel, since
$\mathcal B_\alpha\mathbf{1}=0$.

It remains to incorporate the nonembeddable resonant
derivatives without modifying this asymptotic limit.
To this end, we introduce the intermediate
population propagator
\begin{equation}
    G_P(\tau)=E_P(\tau)
    +(F_0-\Pi_0)(1-e^{-\gamma\tau})^2,
    \label{S:eq:coherent_propagator}
\end{equation}
where $\Pi_0=E_P(\infty)$ is the stationary
population projector onto the ground state and
$\gamma>0$ is a characteristic relaxation rate
of order $\lambda^2$.

By construction, the propagator preserves trace,
leaves the ground state invariant, and satisfies the resonant matching constraint
\eqref{S:eq:intermediate_expansion}, which in the
population sector reduces to
\begin{equation}
    G_P(\tau)=P+\tau\mathcal D_P+O(\lambda^4)
\end{equation}
at fixed $\tau$, thereby incorporating both
embeddable and nonembeddable resonant derivatives
of TCL$_4$. At late times,
\begin{equation}
    G_P(\infty)=F_0,
\end{equation}
so that only the ground-state survival contribution
enters the asymptotic memory kernel.

For the intermediate coherence propagator, we retain
the Davies form
\begin{equation}
    G_Q(\tau)=e^{(\mathcal L_0+\mathcal D_Q)\tau}Q,
    \qquad
    \mathcal D_Q=Q\mathcal D_\infty Q.
\end{equation}
Since the coherence sector is traceless, no analogous
trace-preserving completion is required.

We refer to the resulting asymptotic dynamical map
as the \emph{memory-retaining Khalfin map}, since
the intermediate population propagator retains
partial information about its initial state
even in the long-time limit.

\paragraph{Remark.}
This construction explains why the resummation
restricted to embeddable resonant derivatives in
Refs.~\cite{Lampert2025,Davidovic2026} recovers the
memory-retaining Khalfin map. The previously
neglected nonembeddable resonant derivatives can be
incorporated while confining the asymptotic
trace-restoring correction to the identity direction,
which is invisible to the memory kernel.
The Khalfin map obtained in that work is thus
consistent with the full TCL$_4$ resonant matching
constraints, but is not uniquely selected by them.
The frequency-renormalization picture developed in
Refs.~\cite{Lampert2025,Davidovic2026} survives in
the memory-retaining limit but is insufficient
in the memoryless limit, where
intermediate population transfers modify the
leading Khalfin contribution.

\subsubsection{Finite-temperature extension}

We extend the memory-retaining reference limit to
finite temperature by replacing the ground-state
selector $\delta_{n0}$ with the Gibbs weight
$w_n=e^{-\beta E_n}/Z$,
\begin{align}
F_\beta p_n
=w_np_n+(1-w_n)\frac{\mathbf{1}}{N}.
\label{S:eq:thermal_coherent_intermediary}
\end{align}
As at zero temperature, the identity contribution
ensures trace preservation without contributing
to the memory kernel, since
$\mathcal B_\alpha\mathbf{1}=0$.

The intermediate population propagator becomes
\begin{align}
G_P(\tau)
=E_P(\tau)
+(F_\beta-\Pi_\beta)(1-e^{-\gamma\tau})^2,
\label{S:eq:thermal_coherent_propagator}
\end{align}
where $\gamma=O(\lambda^2)$ is a characteristic
population relaxation rate,
\begin{align}
E_P(\tau)=e^{\mathcal D_P\tau}P
\end{align}
is the Davies population propagator at inverse
temperature $\beta$, and
\begin{align}
\Pi_\beta X=\rho_\beta\Tr X,\qquad
\rho_\beta=\sum_n w_np_n,
\end{align}
is its stationary population projector.

By construction, $G_P(\tau)$ preserves trace,
approaches $F_\beta$ at late times, and satisfies
\begin{align}
G_P(\tau)=P+\tau\mathcal D_P+O(\lambda^4)
\end{align}
at fixed $\tau$, thereby satisfying the TCL$_4$
resonant matching constraints.

Since
\begin{align}
\mathcal B_\alpha F_\beta p_n
=w_n\mathcal B_\alpha p_n,
\end{align}
we define the asymptotic population-mediated memory
kernel as
\begin{align}
J^S_{P,\mathrm{as}}(\tau)
=\sum_\alpha
\mathcal B_\alpha F_\beta P\mathcal M_\alpha(\tau).
\end{align}
Explicitly,
\begin{align}
J^S_{P,\mathrm{as}}(\tau)X
={}&
\sum_{\alpha,n}w_n[p_n,A_\alpha]
\notag\\
&\times\Big[
C_\alpha(\tau)\langle n|A_\alpha X|n\rangle
\notag\\
&\qquad-
C_\alpha^*(\tau)\langle n|XA_\alpha|n\rangle
\Big].
\label{S:eq:thermal_memory_retaining_kernel}
\end{align}
This expression holds for arbitrary Hermitian
coupling operators, including those with nonzero
diagonal matrix elements.
\emph{Equations~\eqref{S:eq:thermal_coherent_propagator}
and~\eqref{S:eq:thermal_memory_retaining_kernel}
provide a direct prescription for constructing
the memory-retaining intermediate population
propagator and its asymptotic memory kernel,
respectively.}

The corresponding Khalfin maps follow from the
low-frequency expansion of the resolvent and are
derived in Sec.~\ref{S:app:khalfin_maps}.

\subsection{Memoryless Khalfin map}

In the memoryless limit, we
retain the full Davies population propagator,
\begin{equation}
    G_P(\tau)=E_P(\tau).
\end{equation}
No further completion is required.
Provided the Davies dynamics has a unique stationary
state, the intermediate population propagator loses
all memory of its initial state at late times.
We refer to the resulting asymptotic dynamical map
as the \emph{memoryless Khalfin map}.

\section{Khalfin maps from the low-frequency resolvent}
\label{S:app:khalfin_maps}

This section derives the Khalfin maps quoted in the main
text, Eqs.~\eqref{eq:general_scattering_khalfin},
\eqref{eq:scattering_khalfin}, \eqref{eq:coherent_khalfin},
and~\eqref{eq:SBM_Khalfin}. It also extends them to finite
temperature and to the biased SBM of
Fig.~\ref{fig:projectivity}. We set $\epsilon=1$ in
Eq.~\eqref{eq:NZ} and assume that $H_S$ is nondegenerate.

\subsection{General formula}
\label{S:app:kh_general}

With the Laplace transform
$\hat f(z)=\int_0^\infty dt\,e^{-zt}f(t)$,
Eq.~\eqref{eq:NZ} gives
\begin{equation}
\hat\Lambda(z)=\big[z-\mathcal L_0-\hat J(z)\big]^{-1}.
\label{S:eq:laplace_map}
\end{equation}
We write the intermediate propagator as a sum of
exponential components, $G(\tau)=\sum_ke^{\mu_k\tau}G_k$.
For the kernel of Eq.~\eqref{eq:general_kernel},
\begin{equation}
\hat J(z)=\sum_{\alpha,k}\mathcal B_\alpha G_k
\big[\hat C_\alpha(z-\mu_k)A_{\alpha,L}
-\hat C^{*}_\alpha(z-\mu_k)A_{\alpha,R}\big],
\label{S:eq:jhat}
\end{equation}
where $\hat C^{*}_\alpha(w)=\int_0^\infty d\tau\,
e^{-w\tau}C^*_\alpha(\tau)$. Because
$C_\alpha(\tau)\propto\tau^{-(s+1)}$ at late times,
$\hat C_\alpha(w)$ is nonanalytic at $w=0$: it contains
$w^s$, or $w\ln w$ at $s=1$. Hence $\hat J(z)$ has a
branch point at each $z=\mu_k$.

Branch points with $\operatorname{Re}\mu_k<0$ produce
exponentially damped contributions. The algebraic Khalfin
tail comes from the branch points on the imaginary axis,
$z_b=\mu_b$ with $\operatorname{Re}\mu_b=0$. These belong
to the nondecaying components $G_b$ of the intermediate
propagator. Near $z_b$ we split
$\hat J=\hat J_{\rm reg}+\hat J_{\rm sing}$ into its
analytic and nonanalytic parts, and expand
Eq.~\eqref{S:eq:laplace_map} to first order in
$\hat J_{\rm sing}$, which vanishes at $z_b$. The inverse
transform of $\hat J_{\rm sing}$ is the late-time
behavior of $e^{z_b\tau}J_b(\tau)$, where
$J_b(\tau)=\sum_\alpha\mathcal B_\alpha G_b
\mathcal M_\alpha(\tau)$. Hence
\begin{align}
\Lambda_{\rm Kh}(t)&=\sum_be^{z_bt}\,
\mathcal R(z_b)\,J_b(t)\,\mathcal R(z_b),
\label{S:eq:khalfin_general}\\
\mathcal R(z)&=\big[z-\mathcal L_0-\hat J(z)\big]^{-1}.
\nonumber
\end{align}
The $z$ dependence of $\mathcal R$ near $z_b$ gives
corrections of order $t^{-(s+2)}$. The second order in
$\hat J_{\rm sing}$ gives corrections of order
$t^{-(2s+1)}$. When $\mathcal R$ is evaluated with the
kernel's own $\hat J$, Eq.~\eqref{S:eq:khalfin_general}
gives the exact coefficient of the $t^{-(s+1)}$ tail of
the corresponding NZ map.

At $z_b=0$, Eq.~\eqref{S:eq:khalfin_general} has a simple
time-domain reading. A single bath correlation spans the
long interval $t$. Before and after it, the system
propagates with the full map, but only for times of the
order of its relaxation time. This propagation therefore
enters only through its time integral,
$\Lambda_{\rm Kh}(t)\simeq\big[\int_0^\infty dt'\,
\Lambda(t')\big]J_0(t)\big[\int_0^\infty dt''\,
\Lambda(t'')\big]$ on traceless operators.

The zero-frequency resolvent requires care, because
$\hat\Lambda(z)$ has the stationary pole
$\rho_{\rm ss}\Tr(\cdot)/z$. Trace preservation implies
that $\mathcal L_0+\hat J(z)$ maps every operator into the
traceless subspace $V_0$, and it is invertible on $V_0$.
We therefore define
\begin{equation}
\mathcal R\equiv\mathcal R(0)
=-\big[\mathcal L_0+\hat J(0)\big]^{-1}\big|_{V_0}
=\int_0^\infty dt\,\Lambda(t)\big|_{V_0}.
\label{S:eq:R0}
\end{equation}
The output of $J_0$ is a commutator,
$\mathcal B_\alpha X=[X,A_\alpha]$, and is therefore
traceless. Equation~\eqref{S:eq:khalfin_general} with
Eq.~\eqref{S:eq:R0} is thus complete for traceless inputs.
For the memoryless kernel, $\mathcal R$ is the resolvent
$\mathcal R_{\rm ML}$ of the main text. An input with
nonzero trace adds a contribution from the stationary pole,
$\mathcal R\hat J_{\rm sing}(z)\rho_{\rm ss}\Tr\rho/z$. Since
$\hat J_0(z)/z$ is the Laplace transform of
$\int_0^td\tau\,J_0(\tau)=\int_0^\infty d\tau\,J_0(\tau)
-\int_t^\infty d\tau\,J_0(\tau)$, and the constant only
shifts the stationary state, this contribution is the
affine term
\begin{equation}
\Lambda_{\rm aff}(t)\rho=-\mathcal R
\Big[\int_t^\infty d\tau\,J_0(\tau)\Big]
\rho_{\rm ss}\Tr\rho,
\label{S:eq:affine_general}
\end{equation}
which decays as $t^{-s}$ and describes the algebraic
approach to the stationary state.

For the admissible kernels, we use the finite-temperature
form of Eq.~\eqref{eq:interpolated_propagator}, with
$F_0$ and $\Pi_0$ replaced by $F_\beta$ and $\Pi_\beta$
[Eq.~\eqref{S:eq:thermal_coherent_propagator}]. The coherence
propagator $G_Q$ decays, and
$G_{P,W}(\infty)=W\Pi_\beta+(1-W)F_\beta$. The only branch
point on the imaginary axis is then $z_b=0$. For the Born
kernel, $G(\tau)=e^{\mathcal L_0\tau}
=\sum_bP_be^{-\mathrm ib\tau}$, and every Bohr frequency
gives a branch point, $z_b=-\mathrm ib$ with $G_b=P_b$.

\subsection{Zero-frequency resolvent at leading order}
\label{S:app:kh_resolvent}

At leading order in the coupling, $\hat J(0)$ is the same
for all admissible kernels and for the Born kernel, since
their intermediate propagators agree at
$O(\lambda^0)$ for $\tau\ll\lambda^{-2}$. Its population
block is $P\hat J(0)P=\mathcal D_P$. On $V_0$, the blocks
of Eq.~\eqref{S:eq:R0} are
\begin{align}
Q\mathcal RQ&=-\mathcal L_0^{-1}Q+O(\lambda^2),
&
P\mathcal RP&=-\mathcal D_P^{-1}+O(1),
\notag\\
P\mathcal RQ&\simeq\mathcal D_P^{-1}\hat J_{PQ}(0)
\mathcal L_0^{-1}Q,
&
Q\mathcal RP&\simeq\mathcal L_0^{-1}\hat J_{QP}(0)
\mathcal D_P^{-1},
\label{S:eq:R0_blocks}
\end{align}
where $\mathcal D_P^{-1}$ is the inverse on traceless
populations and $\hat J_{PQ}=P\hat JQ$. Thus
$Q\mathcal Re_{xy}=-\mathrm ie_{xy}/\omega_{xy}$: a
coherence contributes for a time of order
$1/\omega_{xy}$. A traceless population persists for its
relaxation time, and $P\mathcal RP=O(\lambda^{-2})$. The
mixed blocks are $O(1)$, because a coherence feeds
populations at a rate of order $\lambda^2$, and these
populations persist for a time of order $\lambda^{-2}$.
For a two-level system the mixed blocks vanish unless the
coupling operator has diagonal elements.

\subsection{Memoryless map}
\label{S:app:kh_ML}

For $G_P(\infty)=\Pi_\beta$, $J_0$ is the kernel of
Eq.~\eqref{eq:scattering_kernel}, and
Eq.~\eqref{S:eq:khalfin_general} gives
Eq.~\eqref{eq:general_scattering_khalfin}. No expansion in
the coupling is involved. The output lies in the span of
$\mathcal R_{\rm ML}\mathcal B_\alpha\rho_\beta$, one
direction per bath, so the rank of the Khalfin map is
bounded by the number of independent baths.

At leading order, the coherence-to-coherence block
follows from Eq.~\eqref{S:eq:R0_blocks}. Since $\rho_\beta$ is diagonal,
$\mathcal B_\alpha\rho_\beta=[\rho_\beta,A_\alpha]$ is a
pure coherence for any $A_\alpha$, and
$Q\mathcal R\mathcal B_\alpha\rho_\beta
\simeq-\mathcal L_0^{-1}[\rho_\beta,A_\alpha]
=\mathrm iX_{\alpha,\beta}$. For a coherence input $\rho$,
\begin{equation}
\Tr(A_\alpha\mathcal R\rho)
=\Tr(A_\alpha Q\mathcal RQ\rho)
+\sum_n(A_\alpha)_{nn}(P\mathcal RQ\rho)_{nn}.
\end{equation}
The second term vanishes for coupling operators with
vanishing diagonal elements. The first equals
$-\mathrm i\Tr[(Y_{\alpha,-}-Y_{\alpha,+})\rho]$, which
gives Eq.~\eqref{eq:scattering_khalfin}.

\subsection{Memory-retaining map}
\label{S:app:kh_MR}

For $G_P(\infty)=F_\beta$, $J_0$ is the kernel of
Eq.~\eqref{S:eq:thermal_memory_retaining_kernel}. Since
$\mathcal B_\alpha\mathbf 1=0$, only the terms
$w_n\mathcal B_\alpha p_n$ contribute, and
$Q\mathcal R\mathcal B_\alpha p_n\simeq\mathrm iX_{\alpha n}$,
with $X_{\alpha n}$ defined in the main text. For a
coherence input and coupling operators with vanishing
diagonal elements,
$\langle n|A_\alpha\mathcal R\rho|n\rangle
\simeq-\mathrm i\Tr(X_{\alpha n,-}\rho)$ and
$\langle n|(\mathcal R\rho)A_\alpha|n\rangle
\simeq\mathrm i\Tr(X_{\alpha n,+}\rho)$. Hence
\begin{align}
\Lambda_{{\rm Kh},QQ}^{\rm MR}(t)\rho
=\sum_{\alpha,n}w_nX_{\alpha n}\big[
&C_\alpha(t)\Tr(X_{\alpha n,-}\rho)
\notag\\
+&C_\alpha^*(t)\Tr(X_{\alpha n,+}\rho)\big],
\label{S:eq:thermal_coherent_Khalfin}
\end{align}
where $C_\alpha$ is the thermal BCF. At zero temperature
only $n=0$ contributes, and
Eq.~\eqref{S:eq:thermal_coherent_Khalfin} reduces to
Eq.~\eqref{eq:coherent_khalfin}. The rank is then again
bounded by the number of baths.

For coupling operators with nonzero diagonal elements,
$a_{\alpha n}=\langle n|A_\alpha|n\rangle$, the mixed blocks
of Eq.~\eqref{S:eq:R0_blocks} contribute at the same order.
Section~\ref{S:app:kh_biased} works them out for the SBM.
In addition, the affine term follows from
Eq.~\eqref{S:eq:affine_general} with
$\rho_{\rm ss}=\rho_\beta$ and
$J_0(\tau)\rho_\beta=2\mathrm i\sum_{\alpha,n}
w_n^2a_{\alpha n}C_{\alpha,I}(\tau)\mathcal B_\alpha p_n$.
Its coherence part is
\begin{equation}
Q\Lambda_{\rm aff}^{\rm MR}(t)\rho
=2\Tr\rho\sum_{\alpha,n}w_n^2a_{\alpha n}X_{\alpha n}
\int_t^\infty d\tau\,C_{\alpha,I}(\tau).
\label{S:eq:thermal_affine_Khalfin}
\end{equation}

\subsection{Scattering parameter and the spin--boson model}
\label{S:app:kh_W}

Since $G_{P,W}(\infty)=W\Pi_\beta+(1-W)F_\beta$, and
$\mathcal R$ does not depend on $W$ at leading order,
\begin{equation}
\Lambda_{{\rm Kh},W}=W\Lambda_{\rm Kh}^{\rm ML}
+(1-W)\Lambda_{\rm Kh}^{\rm MR}.
\end{equation}
For the SBM with $H_S=\Delta\sigma_z/2$ and
$A=\sigma_x/2$, $X_g=-X_e=\sigma_x/(2\Delta)$ and
$X_{g,+}=Y_+=e_{eg}/(2\Delta)$. Therefore
$X_{\alpha,\beta}=z_\beta\sigma_x/(2\Delta)$, with
$z_\beta=\tanh(\beta\Delta/2)$, and
$Y_--Y_+=-\mathrm i\sigma_y/(2\Delta)$. In the
Pauli-transfer representation
$\bar\Lambda_{ij}=\frac12\Tr[\sigma_i\Lambda\sigma_j]$,
with $i,j\in\{x,y\}$,
\begin{equation}
\bar\Lambda_{{\rm Kh},W}(t)=\frac{1}{2\Delta^2}
\begin{pmatrix}
(1-W)C_R(t)&(1+W)z_\beta C_I(t)\\
0&0
\end{pmatrix}.
\label{S:eq:thermal_W_SBM}
\end{equation}
Here $C_R$ is the real part of the thermal BCF, and $C_I$
does not depend on temperature. At zero temperature
$z_\beta=1$, and Eq.~\eqref{S:eq:thermal_W_SBM} reduces to
Eq.~\eqref{eq:SBM_Khalfin}.

Every member of the family has the single output direction
$\sigma_x$. Its input direction is set by the phase of
$(1-W)C_R+\mathrm i(1+W)z_\beta C_I$. At zero temperature,
the memory-retaining case $W=0$ reproduces the Khalfin map
obtained by nonperturbative resummation of divergent
time-local generators~\cite{Davidovic2026}. For an
initial coherence along $\sigma_x$, the algebraic decay
governed by $C_R$ also appears in the early results of
Chakravarty and Leggett~\cite{Chakravarty1984,Leggett1987}.

For a two-level system, $2F_\beta-\Pi_\beta=P$ at any
temperature. The value $W=-1$ therefore turns
$G_{P,W}(\infty)$ into the nondecaying population part of
the free propagator, and the zero-frequency branch of the
Born kernel coincides with $W=-1$. The Born map has, in
addition, branches at $z_b=\pm\mathrm i\Delta$
(Sec.~\ref{S:app:kh_biased}). In this sense, $W=-1$
reproduces the Born Khalfin map only formally.

\subsection{Biased spin--boson model}
\label{S:app:kh_biased}

We use the energy form of the Leggett model,
Eq.~\eqref{S:eq:energy_form}, at zero temperature:
$H_S=\Omega\sigma_z/2$ and $A=(\sigma_x+\xi\sigma_z)/2$,
with $\lambda^2$ replaced by $\lambda^2/(1+\xi^2)$ in
$C(\tau)$. The Davies population relaxation rate is
$\gamma_1=J(\Omega)/2$, and
\begin{equation}
K(\Omega)=\int_0^\infty d\tau\,C_R(\tau)
e^{\mathrm i\Omega\tau}=\gamma_1+2\mathrm i\delta,
\end{equation}
where $\delta=(S_\Omega-S_{-\Omega})/4$ is the Lamb shift of
the coherence frequency. Equation~\eqref{S:eq:R0_blocks}
maps the traceless inputs to
\begin{align}
\mathcal R\sigma_x&=\frac{\sigma_y}{\Omega}
-\frac{2\xi\delta}{\Omega\gamma_1}\sigma_z,
\qquad
\mathcal R\sigma_y=-\frac{\sigma_x+\xi\sigma_z}{\Omega},
\notag\\
\mathcal R\sigma_z&=\frac{\sigma_z}{\gamma_1}
+\frac{\xi}{\Omega}\sigma_y
-\frac{2\xi\delta}{\Omega\gamma_1}\sigma_x.
\label{S:eq:R0_biased}
\end{align}
A coherence feeds the population $\sigma_z$ at a rate
proportional to $\xi K(\Omega)$, and this population
relaxes at the rate $\gamma_1$. Because
$\operatorname{Re}K(\Omega)=\gamma_1$, the population
$-\xi\sigma_z/\Omega$ in $\mathcal R\sigma_y$ does not
depend on the coupling.

On the output side, $\mathcal Bp_g=[p_g,A]
=-\mathrm i\sigma_y/2$ and
$\mathcal R\mathcal Bp_g=\mathrm iA/\Omega$. This output
direction holds for every kernel of the form of
Eq.~\eqref{eq:general_kernel}, at any coupling. Indeed,
$\mathcal M(\tau)A\propto A^2\propto\mathbf 1$, $G$ maps
$\mathbf 1$ to a population, and $\mathcal B$ maps every
population to a multiple of
$[p_g,A]=-(\mathrm i/\Omega)\mathcal L_0A$. Hence
$\hat J(0)A\propto\mathcal L_0A$, and
$[\mathcal L_0+\hat J(0)]A\propto\mathcal L_0A\propto
\mathcal Bp_g$. Applying $\mathcal R$, which inverts
$-[\mathcal L_0+\hat J(0)]$ on $V_0$, gives
$\mathcal R\mathcal Bp_g\propto A$.

The input of the $C_R$ term is fixed exactly as well.
Every output of the kernel is a commutator with $A$, so
$\Tr[A\hat J(0)Y]=0$ for every $Y$: the memory kernel
cannot change $\langle A\rangle$ directly. With
$Y=\mathcal RX$ and $(\mathcal L_0+\hat J(0))\mathcal R=-1$
on $V_0$, this gives
$\tfrac12\Tr(\sigma_y\mathcal RX)=\Tr(AX)/\Omega$, since
$\Tr(A\mathcal L_0Y)=-\tfrac{\Omega}{2}\Tr(\sigma_yY)$. Since
$J_0^W(t)X=\mathcal Bp_g\big[\langle g|\mathcal M(t)X|g\rangle
+W\langle e|\mathcal M(t)X|e\rangle\big]$, the
zero-frequency Khalfin map has rank one:
\begin{align}
\Lambda_{{\rm Kh},W}(t)X
=-\frac{A}{\Omega}\Big[&(1+W)C_I(t)\Tr(A\mathcal RX)
\notag\\
-&(1-W)C_R(t)\,\Tr(AX)/\Omega\Big].
\label{S:eq:biased_rank_one}
\end{align}
Up to a common prefactor, which equals $-1/\Omega$ at
leading order, this form holds at any coupling. The two
components of the BCF couple to different quantities: $C_I$
to the time integral of $\langle A\rangle$,
$\Tr(A\mathcal RX)=\int_0^\infty dt\,\Tr[A\Lambda(t)X]$,
and $C_R$ to its initial value $\Tr(AX)$.
With Eq.~\eqref{S:eq:R0_biased}, and keeping the leading
coefficient of $C_R$ and of $C_I$ in each entry, the
Pauli-transfer representation with $i,j\in\{x,y,z\}$ is
\begin{equation}
\bar\Lambda_{{\rm Kh},W}(t)=\frac{1}{2\Omega^2}
\begin{pmatrix}1\\0\\\xi\end{pmatrix}
\begin{pmatrix}v_x&v_y&v_z\end{pmatrix},
\label{S:eq:biased_khalfin}
\end{equation}
where
\begin{align}
v_x&=(1-W)C_R+(1+W)\frac{2\xi^2\delta}{\gamma_1}C_I,
\notag\\
v_y&=(1+W)(1+\xi^2)C_I,
\notag\\
v_z&=(1-W)\xi C_R-(1+W)\frac{\xi\Omega}{\gamma_1}C_I.
\label{S:eq:biased_vertex}
\end{align}
At $\xi=0$, Eq.~\eqref{S:eq:biased_khalfin} reduces to
Eq.~\eqref{eq:SBM_Khalfin}.

\paragraph{Bias dependence of the Khalfin tail.}
Equation~\eqref{S:eq:biased_khalfin} explains how the
Khalfin transition in Fig.~\ref{fig:projectivity} depends
on the bias. First, the output direction is $A$ for every
$W$. Second, the noise term $C_R$ enters with the weight
$1-W$ and depends only on the initial value
$\Tr(AX)=\langle A\rangle_0$: it couples to
$\int_0^\infty dt\,\Tr[A\mathcal L_0\Lambda(t)X]$, which
equals $\int_0^\infty dt\,d\langle A\rangle/dt
=-\langle A\rangle_0$ because the memory kernel cannot
change $\langle A\rangle$ directly. Third, the response
term $C_I$, which both limits share with the weight $1+W$,
depends on the time integral
$\Tr(A\mathcal RX)=\int_0^\infty dt\,\langle A(t)\rangle$,
and the bias enhances it. A coherence input acquires the
factor $1+\xi^2$, because the population that it creates
couples to the bath through the diagonal part of $A$. A
population input carries the weight $\xi\Omega/\gamma_1$
relative to the bare coherence vertex, because it persists
for the relaxation time $1/\gamma_1$ rather than for the
period $1/\Omega$. Relative to the $C_R$ term, the $C_I$
term is larger by about
$(\xi\Omega/\gamma_1)|\cot(\pi s/2)|/\sqrt{1+\xi^2}$, where
$\sqrt{1+\xi^2}$ is the weight of the $C_R$ term along $A$:
by factors of 2--5 at $\xi=1$ and 7--20 at $\xi=2$ for
$0.6\leq s\leq0.8$. The $C_R$ term is thus outweighed, not
eliminated.

At large $\xi$ and away from $s=1$, both admissible limits
are therefore dominated by the same $C_I$ term and differ
only in amplitude, by the factor $1+W$. Since the
transition time depends only logarithmically on the
amplitude, the two limits collapse at nearly the same time.
Near $s=1$, however, $C_I/C_R\to\cot(\pi s/2)$ becomes
small, and the $(1-W)C_R$ term of the memory-retaining map
becomes comparable to the $C_I$ term and interferes
destructively with it. This produces the cusp of the
memory-retaining map slightly below $s=1$
(Sec.~\ref{S:app:results}).

\paragraph{Born map.}
For $W=-1$, Eq.~\eqref{S:eq:biased_khalfin} gives
$\bar\Lambda_{\rm Kh}=\Omega^{-2}C_R(t)\,uu^T$ with
$u=(1,0,\xi)^T$; for the Born kernel this zero-frequency
term holds exactly, at any coupling. The Born kernel has no
$C_I$ term at zero frequency: for a two-level system and
traceless $X$, the $C_I$ term acts through
$\{A,X\}\propto\mathbf 1$, which the free intermediate
propagator leaves unchanged and $\mathcal B_\alpha$
annihilates. The Born kernel has,
in addition, branches at $z_b=\pm\mathrm i\Omega$, because
its intermediate propagator $e^{\mathcal L_0\tau}$ keeps
the coherences undamped. At $\xi=0$, these branches produce
the population entry
\begin{equation}
\bar\Lambda_{zz}(t)=\frac{C_R(t)\cos(\Omega t)}{\Omega^2},
\end{equation}
with the same amplitude as the coherence entry
$\bar\Lambda_{xx}=C_R/\Omega^2$. For $\xi\neq0$,
$\mathcal R(\pm\mathrm i\Omega)$ is resonant on the
coherences, $\mathcal R_{21,21}(\mathrm i\Omega)\simeq
1/(\Gamma_2-\mathrm i\delta)$ with $\Gamma_2=\gamma_1/2$.
The pure-dephasing part $-\xi^2C_R$ of the kernel then
gives
\begin{equation}
\Lambda_{21,21}(t)\simeq-\frac{\xi^2C_R(t)\,
e^{\mathrm i\Omega t}}{(\Gamma_2-\mathrm i\delta)^2},
\end{equation}
which exceeds the zero-frequency term by a factor of order
$\lambda^{-4}$. This term rotates the coherence plane at
the frequency $\Omega$ and has two equal singular values.
In both cases, the Born tail has at least two comparable
modes, and $\sigma_2/\sigma_1$ does not tend to zero. In the
NZ solutions of Fig.~\ref{fig:projectivity} at
$300\leq t\leq400$, the ratio $\sigma_2/\sigma_1$ of the
Born map oscillates with an envelope between $0.49$ and
$0.86$ at $\xi=0$. At $\xi=0.1$, $1$, and $2$, its median
is $0.43$--$0.64$, $0.88$--$0.92$, and $0.95$--$0.97$,
respectively ($s=0.72$, $0.90$, $1.10$).

\paragraph{Validity.}
The leading-order expressions require $\mathcal R$ at
leading order. At the couplings of
Figs.~\ref{fig:khalfin} and~\ref{fig:projectivity},
$\lambda^2\omega_c$ is not small: at $\xi=0$ the Lamb shift
is $\delta/\Delta=-0.07$ to $-0.28$. The formally
subleading corrections to $\mathcal R$ are therefore
sizable. At $\xi=0$, the coefficient of
Eq.~\eqref{S:eq:khalfin_general}, evaluated with the exact
$\mathcal R$ of each kernel, differs from
Eq.~\eqref{eq:SBM_Khalfin} by $7$--$18\%$ for $W=0$ and by
$28$--$43\%$ for $W=1$. It agrees with the time-domain NZ
solutions to about $2\%$ at $t=250$. The same corrections
change the amplitude of the Born population tail at $\xi=0$
to $0.49$--$0.86$ of the coherence entry, with a phase shift
of $19^\circ$--$27^\circ$. The figures of the main text use
the full NZ solutions (Sec.~\ref{S:app:numerics}). The
leading-order expressions serve to interpret them.

\section{Thermodynamic consistency}
\label{S:app:thermo}

The stationary coherences are already accurate
through $O(\lambda^2)$, since the Born memory kernel
shares the stationary state of the Redfield equation,
which reproduces the mean-force Gibbs coherences
to this order. Thus, only the population block requires further
analysis.

\subsection{Unbiased spin--boson model}

For the unbiased SBM, with $H_S=\Delta\sigma_z/2$
and $A=\sigma_x/2$, the population and coherence
blocks are decoupled. The population memory kernel
depends exclusively on the intermediate coherence
propagator $G_Q(\tau)$ and is therefore independent
of $W$. Only the coherence block depends on the
scattering parameter.

We introduce the notation
$\Gamma_\pm=J_\pm+\mathrm{i}S_\pm=\Gamma(\pm\Delta)$,
the population relaxation rate
\begin{equation}
    \gamma_1=\frac{J_++J_-}{2},
\end{equation}
and the Lamb shift
\begin{equation}
    \delta=\frac{S_+-S_-}{4}.
\end{equation}
For the entire class of intermediate propagators
satisfying the resonant matching constraints,
we have
\begin{align}
    G_Q(\tau)e_{eg}
    &=e^{-\mathrm{i}\Delta\tau}
    \left[1-\tau\left(\frac{\gamma_1}{2}
    +\mathrm{i}\delta\right)\right]e_{eg}
    +O(\lambda^4),\\
    G_Q(\tau)e_{ge}
    &=e^{\mathrm{i}\Delta\tau}
    \left[1-\tau\left(\frac{\gamma_1}{2}
    -\mathrm{i}\delta\right)\right]e_{ge}
    +O(\lambda^4).
\end{align}
Substituting these expansions into the memory
kernel and integrating over time yields the
fourth-order corrections to the population
transition rates,
\begin{align}
    w_\downarrow^{(4)}
    &=\frac{\delta}{2}J'_+
    -\frac{\gamma_1}{4}S'_+,\\
    w_\uparrow^{(4)}
    &=-\frac{\delta}{2}J'_-
    -\frac{\gamma_1}{4}S'_-.
\end{align}
The stationary excited-state population correction
is therefore
\begin{equation}
    p_e^{(2)}
    =
    \frac{
    p_g^{(0)}w_\uparrow^{(4)}
    -p_e^{(0)}w_\downarrow^{(4)}
    }{\gamma_1},
\end{equation}
where $p_{e,g}^{(0)}$ are the zeroth-order Gibbs
populations.
Using the differentiated KMS relation,
\begin{equation}
    J'_-=e^{-\beta\Delta}
    \left(\beta J_+-J'_+\right),
\end{equation}
we obtain
\begin{align}
    p_e^{(2)}=\frac{1}{4}\big[
    &p_e^{(0)}S'_+-p_g^{(0)}S'_-
    \notag\\
    &-\beta p_e^{(0)}p_g^{(0)}(S_+-S_-)
    \big],
\end{align}
which coincides with the second-order mean-force
Gibbs population correction~\cite{cresser2021weak}.

In the nonperturbative resummation developed in
Refs.~\cite{Lampert2025,Davidovic2026}, a nonembeddable resonant
contribution had to be incorporated separately
at finite temperature (but not at zero temperature) to recover the correct
equilibrium populations. This is no longer necessary.

\subsection{Biased and multilevel systems}

For general multilevel systems, resonant matching does
not account for all fourth-order contributions required
to recover the mean-force Gibbs state through second
order. The missing nonresonant and
subleading resonant contributions can be incorporated
through an instantaneous correction to the memory
kernel. 

Following Ref.~\cite{TCL4selection}, we decompose
the asymptotic TCL$_4$ population generator as
\begin{equation}
    L^{(4)}_{PP}
    =L_{\rm der}+L_{\rm cross}+N_{\rm rg},
\end{equation}
where $L_{\rm der}$ contains the secularly leading
resonant derivatives and $L_{\rm cross}$ contains
the remaining resonant contributions originating
from the crossing integrals.

For independent baths at a common temperature,
the stationary-equivalent representative of
$L_{\rm cross}$ is, for $n\neq i$,
\begin{align}
(L_{\rm cross}^{\rm std})_{nn,ii}
&=2\sum_{\alpha,\beta}
|A^\alpha_{ni}|^2
(A^\beta_{nn}-A^\beta_{ii})^2
J_{\beta,0}S'_{\alpha,in}
\notag\\
&\quad+2\sum_{\alpha,\beta}
\sum_{k\neq n,i}
|A^\alpha_{ik}|^2|A^\beta_{nk}|^2
\notag\\
&\qquad\times
\left(
J_{\alpha,ik}S'_{\beta,kn}
+J_{\beta,kn}S'_{\alpha,ik}
\right),
\label{S:eq:crossing_derivative}
\end{align}
where $A^\alpha_{nm}=(A_\alpha)_{nm}$,
$J_{\alpha,ab}=J_\alpha(\omega_{ab})$, and
$S'_{\alpha,ab}=\partial_\omega
S_\alpha(\omega_{ab})$. Equation~\eqref{S:eq:crossing_derivative} generalizes
the corresponding single-bath expression in
Ref.~\cite{TCL4selection} to multiple independent
baths at a common temperature. At different bath
temperatures, this procedure is no longer valid.
The diagonal entries follow from trace preservation.

The remaining contribution,
\begin{equation}
    N_{\rm rg}
    =\sum_{\Omega\neq0}L^{(4)}_\Omega,
\end{equation}
is the nonresonant generator.
The sum $L_{\rm der}+L_{\rm cross}$ constitutes
the latent resonant generator introduced in
Ref.~\cite{TCL4selection}.

Resonant matching makes the memory kernel reproduce
$L_{\rm der}$, but in general not the other two
contributions. We therefore add the instantaneous
fourth-order correction
\begin{equation}
\delta J^S(\tau)
=
\lambda^4\delta_+(\tau)
\big[L^{(4)}_{PP}-L^{(4),\rm kernel}_{PP}\big],
\label{S:eq:instantaneous_kernel}
\end{equation}
where $\delta_+(\tau)$ is the Dirac delta function
normalized on the positive half-line, and
$L^{(4),\rm kernel}_{PP}$ is the asymptotic fourth-order
population generator that the memory kernel itself
produces through the NZ-to-TCL conversion. 

By
construction, the corrected kernel has the microscopic
fourth-order population generator. Together with the
coherences, which are already correct (see above), this
fixes the stationary populations through $O(\lambda^2)$,
so that the stationary state is the mean-force Gibbs state
to this order. If the kernel contributes nothing beyond
$L_{\rm der}$, then $L^{(4),\rm kernel}_{PP}=L_{\rm der}$ and
the correction reduces to
$\lambda^4\delta_+(\tau)(N_{\rm rg}+L_{\rm cross})$.
The instantaneous form is justified because the
nonresonant and crossing contributions are secularly
subleading (Sec.~\ref{S:app:tcl4_resonant}). Since $W$
first enters the memory kernel at $O(\lambda^6)$ (End
Matter), $L^{(4),\rm kernel}_{PP}$, and hence the
correction, do not depend on $W$: thermodynamic
consistency does not constrain the scattering
parameter.

Equation~\eqref{S:eq:instantaneous_kernel} assumes that
both population generators have finite late-time limits.
For sub-Ohmic baths with diagonal coupling, the
zero-frequency resonant derivatives grow as $t^{1-s}$, and
the matching remainder of
Eq.~\eqref{S:eq:matching_remainder_scaling} does not vanish
for $s\leq1/2$. This case requires separate treatment.

\subsection{Biased spin--boson model at zero temperature}

For the biased SBM, $H_S=\Omega\sigma_z/2$ and
$A=(\sigma_x+\xi\sigma_z)/2$, the crossing contribution
in Eq.~\eqref{S:eq:crossing_derivative} vanishes at zero
temperature since $J_0=0$. By the TCL$_4$ selection
rule~\cite{TCL4selection}, the remaining instantaneous
correction can be represented, in the stationary NZ
equation, by the virtual coherence pathway
\begin{equation}
    V_{\rm NZ}=K^{(2)}_{PQ}
    \mathcal L_{0,QQ}^{-1}K^{(2)}_{QP},
\end{equation}
where $K^{(2)}=\int_0^\infty d\tau\,J_{\rm B}^S(\tau)$.
The resulting excitation-rate correction is
\begin{equation}
    \delta w_{\rm TC}
    =\frac{\xi^2J_\Omega}{4\Omega}
    (S_{-\Omega}-S_0),
\end{equation}
where the spectral functions include the coupling
strength. A stationary-equivalent realization preserving
both trace and the equation of motion for $\langle A\rangle$
is
\begin{equation}
    \delta J^S(\tau)X=
    \delta_+(\tau)\delta w_{\rm TC}
    (\sigma_z-\xi\sigma_x)\Tr(p_gX).
\end{equation}
The correction vanishes at $\xi=0$ and is independent
of $W$. For the Born kernel, the missing resonant
derivative contribution must also be included, giving
\begin{equation}
    \delta w_{\rm B}
    =\delta w_{\rm TC}-\frac{J_\Omega}{8}S'_{-\Omega}.
\end{equation}

All these corrections are included in the memory kernels
used in Fig.~2, ensuring thermodynamic consistency and
complete positivity of the reduced maps at sufficiently
late times.

\paragraph{Complete positivity.}
We test complete positivity through the smallest
eigenvalue $\lambda_{\min}$ of the normalized Choi matrix
of each map in Fig.~\ref{fig:projectivity}. Without the
correction, all three NZ maps at $\xi=1$ and $2$ violate
complete positivity for $t\gtrsim3.5$, with $\lambda_{\min}$
down to $-0.08$. They are not even positive: their
stationary Bloch vectors lie outside the unit ball, with
lengths up to $1.26$ at $\xi=1$ and $1.32$ at $\xi=2$. With
the correction, the deviation of the stationary state from
the second-order mean-force Gibbs state scales as
$\lambda^4$, and $\lambda_{\min}>0$ for $t\geq1.5$, with one
exception. The Born map at $\xi\leq0.1$ violates complete
positivity at $2\lesssim t\lesssim12$ ($\lambda_{\min}\geq
-0.025$) with or without the correction, so this violation
belongs to the Born kernel itself. Before $t=1.5$, a small
negativity remains: $\lambda_{\min}\geq-10^{-3}$ for
$t\lesssim0.9$ in the memory-retaining and memoryless maps,
and $\lambda_{\min}\geq-2\times10^{-3}$ for $t\lesssim1.4$
in the Born map. It arises because the instantaneous
correction acts before the memory kernel has built up.

\section{Numerical methods}
\label{S:app:numerics}

\subsection{Model and parameters}
\label{S:app:num_model}

All calculations use the spectral density of
Sec.~\ref{S:app:conventions} with $\omega_c=10$, $\Delta=1$,
zero temperature, and a factorized initial state with the
bath in its ground state. To isolate the infrared dependence
of the Khalfin transition from variations of the exponential
decay rate, the coupling depends on $s$ as
\begin{equation}
\lambda^2(s)=\frac{0.1\times10^x}
{1-0.458534x-0.646127x^2-0.660761x^3},
\end{equation}
with $x=s-1$.
With this choice, the coherence decay rate of the uniTEMPO
maps at $\xi=0$, fitted on $10\leq t\leq35$, varies only
between $0.126$ and $0.133$ for $0.6\leq s\leq1.2$. We use
96 equally spaced values of $s$ in this interval.
Figure~\ref{fig:khalfin} shows the unbiased SBM, and
Fig.~\ref{fig:projectivity} the Leggett model,
Eq.~\eqref{S:eq:leggett_model}, with the same $\lambda^2(s)$
for every $\xi$. In both cases we compute the full
dynamical map, i.e., the evolution of all four operator
inputs.

\subsection{Nakajima--Zwanzig solutions}
\label{S:app:num_nz}

The Born, memory-retaining, and memoryless columns of
Figs.~\ref{fig:khalfin} and~\ref{fig:projectivity} are
solutions of Eq.~\eqref{eq:NZ} with the kernel of
Eq.~\eqref{eq:general_kernel}, without further
approximation. The kernel is built from the BCF in closed
form and from the Davies generator
$\mathcal L_0+\mathcal D_\infty$, which we compute as the
secular part of the asymptotic TCL$_2$ generator. The rate
$\gamma$ in Eq.~\eqref{eq:interpolated_propagator} is the
Davies population relaxation rate $\gamma_1$. For the
Leggett model, the kernel is constructed in the energy
eigenbasis, where the secular projection is defined, and
the map is then rotated to the basis of
Eq.~\eqref{S:eq:leggett_model}. For the Leggett model, the
generator also contains the instantaneous correction of
Sec.~\ref{S:app:thermo} as a constant term. At $\xi=0$ the
correction vanishes for the memory-retaining and memoryless
kernels and acts only on the population block of the Born
map, so Figs.~\ref{fig:khalfin} and~\ref{fig:selector} are
unchanged by it.

We integrate on a uniform grid $t_n=nh$. In the memory
integral, the map and the intermediate propagator are
interpolated linearly within each step, while the BCF,
which varies on the short time scale $1/\omega_c$, is
integrated exactly against these interpolants (12-point
Gauss--Legendre quadrature per step). The time step uses
the trapezoidal rule, with the free evolution
$e^{\mathcal L_0h}$ treated exactly. Results for $h=0.05$
and $0.025$ are combined by Richardson extrapolation.
Adding $h=0.0125$ changes the late-time tails
($200\leq t\leq400$) by at most $5\times10^{-5}$ (relative)
at $\xi=0$ and $1.3\times10^{-3}$ at $\xi=2$. With the
correction of Sec.~\ref{S:app:thermo}, the same test at
$s=0.6$, $0.9$, and $1.2$ gives at most $1.5\times10^{-4}$ at
$\xi=2$. The trace is preserved to $5\times10^{-12}$.

\subsection{uniTEMPO}
\label{S:app:num_tempo}

The uniTEMPO column is computed with the uniform
time-evolving matrix-product-operator
method~\cite{Strathearn2018,link2024open}. We use our own implementation,
which we checked against the authors' code and against
hierarchical equations of motion. The time step is
$\delta t=0.1$, with symmetric Trotter splitting. The
influence functional contains the exact discretized BCF up
to the longest simulated time ($t=250$ for
Fig.~\ref{fig:khalfin}, $t=400$ for
Fig.~\ref{fig:projectivity}), followed by a smooth Gaussian
cutoff that affects only later times. It is compressed once
for each value of $s$: at each truncation, the discarded
singular values sum to at most $\varepsilon$ times their
total. The compressed influence functional is then
propagated without further truncation, and the stationary
mode is projected out. All figures use
$\varepsilon=10^{-11}$, except Fig.~\ref{S:fig:drude}
($10^{-12}$).

\paragraph{Convergence.}
At $\xi=0$, tightening $\varepsilon$ from $10^{-10}$ to
$10^{-11}$ changes the transition times by at most $0.1$
and the fitted $W$ (Sec.~\ref{S:app:num_fit}) by at most
$2\times10^{-4}$. At $\xi\leq1$ the transition times change
by at most $2.2$. At $\xi=2$ they are not fully converged:
from $\varepsilon=10^{-11}$ to $10^{-12}$ (tested at five
values of $s$) they move later by 3--7 time units, while
the late tails change by 1--3\%. At $\xi=4$ (20 values of
$s$), the same change of $\varepsilon$ from $10^{-10}$ to
$10^{-11}$ changes the fitted $W$ by at most
$1.5\times10^{-3}$ and $R$ by at most 2.4\%, although the
transition times move by 20--63 time units. Since
tightening $\varepsilon$ shifts the transitions to later
times, the statement in the main text that uniTEMPO
collapses later than both limits at strong dephasing is
conservative.

\subsection{Singular values and the Khalfin mode}
\label{S:app:num_modes}

Figure~\ref{fig:projectivity} shows the ratio
$\sigma_2/\sigma_1$ of the singular values of the traceless
block $\bar\Lambda_{ij}$, $i,j\in\{x,y,z\}$
(Sec.~\ref{S:app:conventions}). After the transition,
$\sigma_1$ is the Khalfin mode. For $\xi=1$ and $2$, away
from the cusps, the memoryless, memory-retaining, and
uniTEMPO maps have $\sigma_2/\sigma_1<5\times10^{-3}$ at
$t=400$, and the local exponent $d\ln\sigma_1/d\ln t$ on
$300\leq t\leq400$ lies within about 0.2 of the
Khalfin exponent $-(s+1)$. The input
direction of this mode is population-like: in the energy
basis, the coherences carry 1--10\% of its weight (up to
21\% in the memory-retaining map), as expected from the
enhanced population vertex (Sec.~\ref{S:app:kh_biased}). Its
output direction is $A$ in the NZ maps, as predicted in
Sec.~\ref{S:app:kh_biased}. In uniTEMPO, by contrast, the
output is the energy-basis coherence $\sigma_x$, with a
population component below 7\%. Because the Khalfin mode
mixes populations and coherences at strong dephasing,
tracking the transition requires the full traceless block.

\subsection{Selective fit of $W$ and $R$}
\label{S:app:num_fit}

For $s\neq1$, $C_R$ and $C_I$ decay with the same power
$t^{-(s+1)}$ and a fixed ratio, $\cot(\pi s/2)$. A fit of
the tail to $C_R(t)$ and $C_I(t)$ alone therefore cannot
separate the two terms: for the memoryless NZ map, whose
exact value is $W=1$, it returns $W=0.87$--$1.22$. We
separate them instead by their dependence on the initial
state. According to Eq.~\eqref{S:eq:khalfin_general}, the
tail is one long bath correlation that connects the
time-integrated early dynamics to the readout. In the
energy basis, the $C_I$ term depends on the time integral
of $\langle A\rangle$, and the $C_R$ term on the time
integral of the $y$ response (Secs.~\ref{S:app:kh_W}
and~\ref{S:app:kh_biased}). We therefore fit the coherence
readout as
\begin{align}
\bar\Lambda_{xX}(t)\simeq{}&a_I\big[M_XC_I(t)
-M^{(1)}_X\dot C_I(t)\big]
\notag\\
&+a_R\big[N_XC_R(t)-N^{(1)}_X\dot C_R(t)\big],
\label{S:eq:selective_fit}
\end{align}
for the inputs $X=x,y$. Here
$M_X=\frac12\int_0^{t_c}dt\,\bar\Lambda_{xX}(t)$ and
$N_X=\frac12\int_0^{t_c}dt\,\bar\Lambda_{yX}(t)$ are
early-time integrals of the map, and $M^{(1)}_X$,
$N^{(1)}_X$ are the corresponding first moments (with an
extra factor $t$ in the integrand), which account for the
finite duration of the early dynamics. For $\xi\neq0$, the
time integral of $\langle A\rangle$ includes the
populations, and the $C_I$ vertices in
Eq.~\eqref{S:eq:selective_fit} become
$\tilde M_X=M_X+\xi Z_X$ and
$\tilde M^{(1)}_X=M^{(1)}_X+\xi Z^{(1)}_X$, with
$Z_X=\frac12\int_0^{t_c}dt\,\bar\Lambda_{zX}(t)$ and
$Z^{(1)}_X$ its first moment. The cutoff
$t_c$ lies well beyond the exponential decay ($t_c=80$ at
$\xi=0$, $t_c=10/\gamma$ in general, with $\gamma$ the
envelope decay rate). Only $a_I$ and $a_R$ are fitted. Before the fit, the
exponential part, fitted on an early window, is subtracted.
The fit window runs from
$t_{\rm on}+(t_{\max}-t_{\rm on})/4$ to $t_{\max}$, where
$t_{\rm on}$ is the transition time and $t_{\max}=400$
($\xi\leq0.2$), 800 ($\xi=1$), or 1200 ($\xi\geq2$).
Starting the window at the midpoint instead changes $W$ by
at most $4\times10^{-4}$ for $\xi\leq2$ and
$1.2\times10^{-3}$ at $\xi=4$; windows that start right
after the transition give $|W-1|$ up to
$1.7\times10^{-3}$ at $\xi=0$. For the leading-order
$W$ family, Eq.~\eqref{eq:SBM_Khalfin} at $\xi=0$ and
Eqs.~\eqref{S:eq:biased_khalfin}--\eqref{S:eq:biased_vertex}
at $\xi\neq0$, this model gives $a_IM_y=R(1+W)/2$ and
$a_RN_x=R(1-W)/2$ with $R=1$ at every $\xi$. Here $M_y$
and $N_x$ are the bare coherence vertices: the bias factor
$1+\xi^2$ of the $C_I$ vertex is contained in $\tilde M_y$.
We therefore define, with the bare vertices,
\begin{equation}
W=\frac{a_IM_y-a_RN_x}{a_IM_y+a_RN_x},
\qquad
R=a_IM_y+a_RN_x .
\label{S:eq:W_R_definition}
\end{equation}
$W$ measures the relative weight of the noise and response
terms, and $R$ the amplitude of the tail relative to the
leading-order formula. For $\xi\neq0$ the fit is performed
in the energy basis with time measured in units of
$1/\Omega$, and the uniTEMPO influence functional extends to
$t=1200$, because at large $\xi$ the transition occurs
late.

\paragraph{Validation.}
On the NZ maps, whose $W$ is known, the fit returns
$W=0.9993$--$1.0001$ (memoryless), $0.040$--$0.055$
(memory-retaining), and $-1.00\pm0.02$ (Born) at $\xi=0$.
For $0.1\leq\xi\leq4$ it returns $0.997$--$1.007$ for the
memoryless map and $-0.009$ to $0.055$ for the
memory-retaining map; the small deviations from 0 and 1 are
higher-order corrections of the maps themselves. At $\xi=0$, the uniTEMPO maps give
$W=0.9990$--$1.0003$ and $R=1.42$--$1.61$ for all 96
values of $s$ in $0.6\leq s\leq1.2$
(Fig.~\ref{fig:khalfin}). Section~\ref{S:app:results} gives
the results for $0\leq\xi\leq4$.

\section{Supplementary numerical results}
\label{S:app:results}

\subsection{Scattering parameter and tail amplitude versus dephasing}

\begin{figure*}[t]
\includegraphics[width=0.85\textwidth]{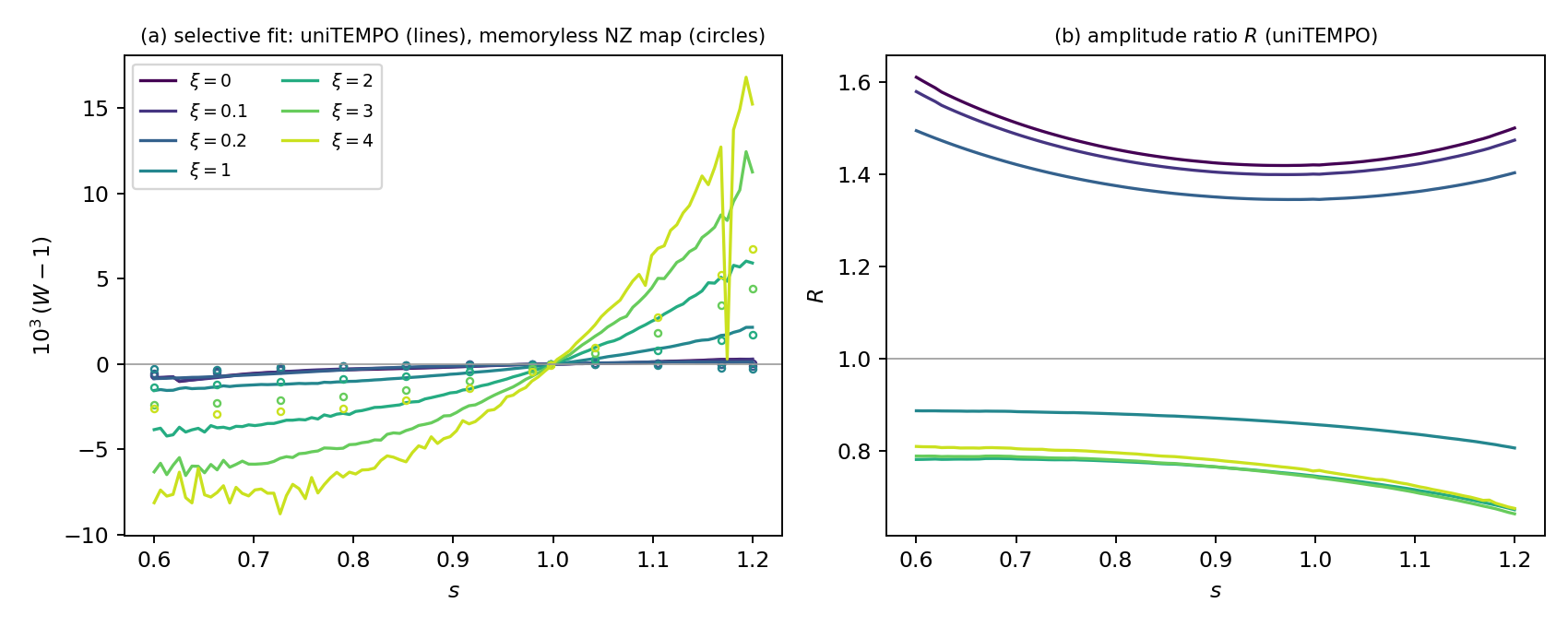}
\caption{Selective fit, Eq.~\eqref{S:eq:W_R_definition}, of
the uniTEMPO maps of the Leggett model for
$0\leq\xi\leq4$ ($\varepsilon=10^{-11}$). (a) $W-1$
(lines), with the fit to the memoryless NZ map (circles)
for comparison. (b) Amplitude ratio $R$. The spike at
$\xi=4$, $s\simeq1.18$ is a single outlier of the fit.}
\label{S:fig:W_R}
\end{figure*}

Figure~\ref{S:fig:W_R} shows $W$ and $R$ for $0\leq\xi\leq4$.
$W$ stays within $1.7\times10^{-2}$ of 1 for every $\xi$
and $s$. The deviation $|W-1|$ grows with $\xi$, is
negative for $s<1$ and positive for $s>1$. For $\xi\geq2$ it
has the same sign as the deviation of the memoryless NZ map
itself, which is two to four times smaller; for $\xi\leq1$
the latter stays below $6\times10^{-4}$. The exact tail therefore remains
memoryless at all dephasing strengths studied.

The amplitude ratio drops from $R=1.35$--$1.61$ at
$\xi\leq0.2$ to $R=0.66$--$0.89$ at $\xi\geq1$. At strong
dephasing, the exact tail is thus weaker than the
leading-order memoryless tail, while its composition of
$C_R$ and $C_I$ stays memoryless. This is the additional
suppression of the Khalfin tail referred to in the main
text; Sec.~\ref{S:app:supermemoryless} shows it in the
singular values of the map.

\subsection{Enhanced suppression of the Khalfin tail}
\label{S:app:supermemoryless}

The delayed onset of projectivity observed in Fig.~2
of the main text for $s\gtrsim0.85$ may originate from
suppression of the dominant Khalfin mode ($\sigma_1$) or
from slower decay of subleading modes, which enters
through $\sigma_2$. To distinguish these effects, we
examine the absolute singular values of the dynamical
map restricted to traceless operators.

\begin{figure*}[t]
    \centering
    \includegraphics[width=\textwidth]{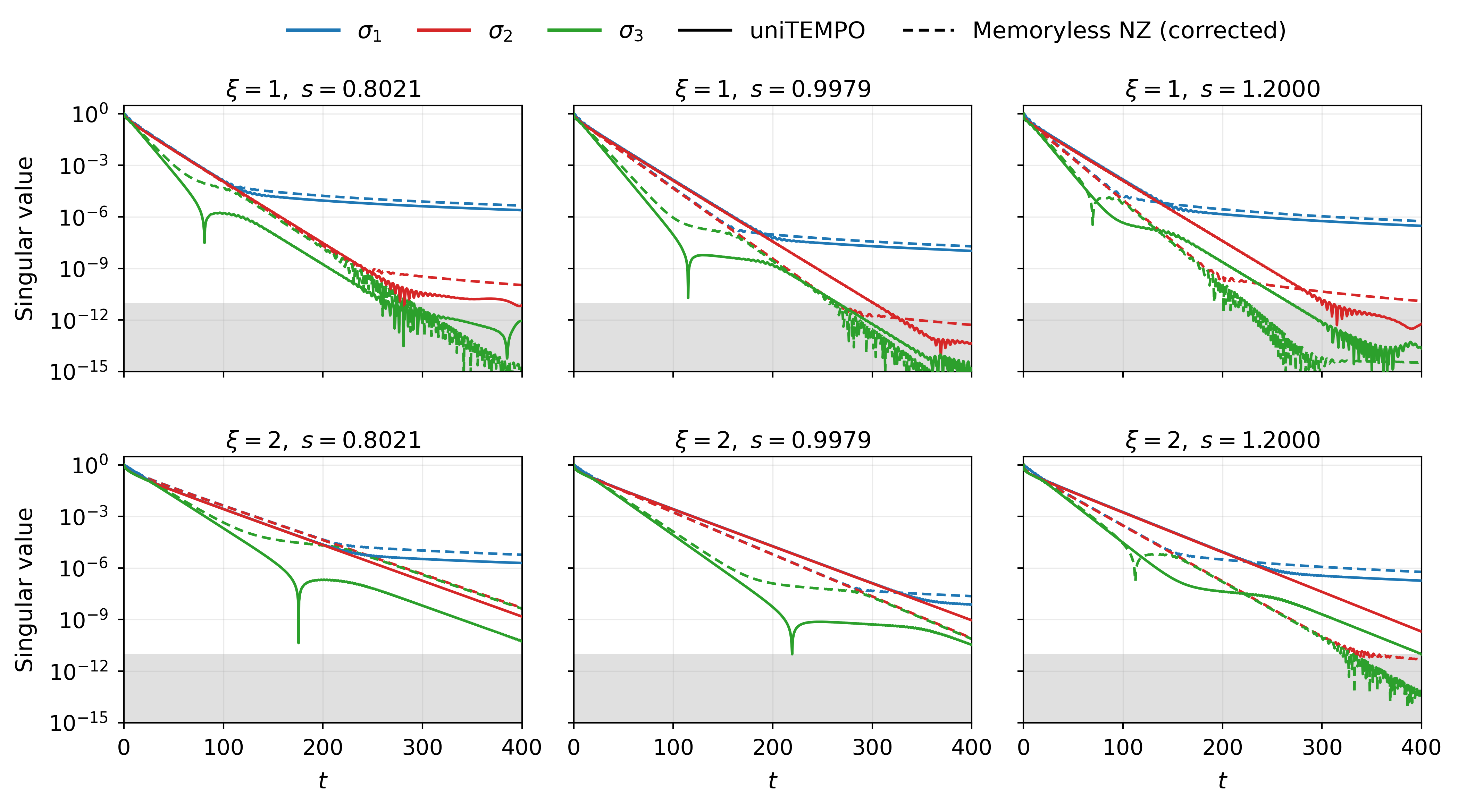}
    \caption{Absolute singular values $\sigma_1$ (blue),
    $\sigma_2$ (red), and $\sigma_3$ (green) of the
    dynamical map restricted to traceless operators.
    Solid lines: uniTEMPO ($\varepsilon=10^{-11}$); dashed
    lines: memoryless NZ dynamics including the
    thermodynamic correction. Gray: values below the
    uniTEMPO truncation level, which are not resolved.
    The sharp dips of $\sigma_3$ are sign changes of
    $\det\Lambda$, at which the map is momentarily not
    invertible. The remaining parameters are as in Fig.~2
    of the main text.}
    \label{S:fig:supermemoryless}
\end{figure*}

Figure~\ref{S:fig:supermemoryless} compares the three
singular values obtained from uniTEMPO with the
memoryless prediction for $\xi=1$ and $2$.
At $t=400$, the dominant singular value is suppressed
by approximately $46\%$ and $68\%$, respectively,
with relatively weak dependence on the spectral
exponent $s$. Part of this reduction reflects a
different output direction of the Khalfin mode: the
energy-basis coherence in uniTEMPO, $A$ in the NZ maps
(Sec.~\ref{S:app:num_modes}). At $\xi=2$, slower decay of
subleading modes also contributes to the delayed onset
of projectivity.

These results support the existence of a
\emph{super-memoryless} regime, in which the Khalfin
tail keeps its memoryless composition ($W\simeq1$,
Fig.~\ref{S:fig:W_R}) but is suppressed beyond the
memoryless prediction. The microscopic origin of this
additional suppression remains an open question.

\subsection{Cusp of the memory-retaining map}

The memoryless tail is proportional to $C_I$, which vanishes
at $s=1$; its cusp is therefore pinned at $s=1$ for every
$\xi$, as in uniTEMPO. The memory-retaining tail contains
both terms, Eqs.~\eqref{S:eq:biased_khalfin}
and~\eqref{S:eq:biased_vertex} with $W=0$. At large $\xi$ the
$C_I$ term dominates because of the enhanced population
vertex: relative to the unbiased coherence vertex, it is
larger by $\xi\Omega/\gamma_1=6$--10 at $\xi=1$ and 30--60 at
$\xi=2$ over $0.6\leq s\leq1.2$. Relative to the $C_R$
term, the $C_I$ term is larger by about
$(\xi\Omega/\gamma_1)|\cot(\pi s/2)|/\sqrt{1+\xi^2}$, i.e.,
by factors of
2--5 ($\xi=1$) and 7--20 ($\xi=2$) for $0.6\leq s\leq0.8$. Near $s=1$, however,
$C_I/C_R\to\cot(\pi s/2)$ becomes small, and the two terms
become comparable. Because they enter the population input
with opposite signs, they interfere destructively there.
The Khalfin amplitude $|v|$ of Eq.~\eqref{S:eq:biased_vertex}
at fixed $|C|$ is smallest at $s_c=0.916$ ($\xi=1$) and
$0.969$ ($\xi=2$), where the transition is latest. In
Fig.~\ref{fig:projectivity}, the latest transitions of the
memory-retaining column occur at $s\simeq0.92$ (a flat
maximum over $0.91\leq s\leq0.95$) and $s\simeq0.97$.
The same balance evaluated with the early-time vertices of
the full maps (Sec.~\ref{S:app:num_fit}) gives $0.917$ and
$0.973$. The cusp therefore marks the destructive
interference of the $C_R$ and $C_I$ terms rather than a
suppression of $C_R$.

\subsection{Drude--Lorentz bath}

\begin{figure*}[t]
\includegraphics[width=0.85\textwidth]{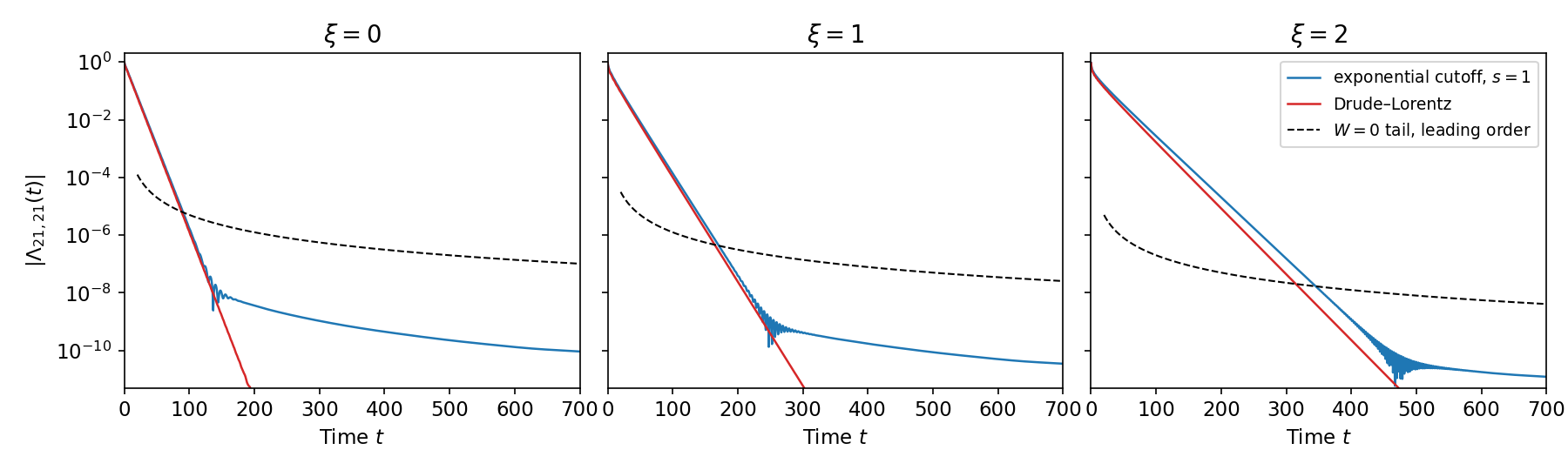}
\caption{uniTEMPO coherence element $|\Lambda_{21,21}(t)|$
(energy basis) of the Leggett model for a Drude--Lorentz
bath, $J(\omega)=2\pi\lambda^2\omega\omega_c^2/
(\omega_c^2+\omega^2)$, and for the exponential cutoff
with $s=1$; both have $\lambda^2=0.1$, $\omega_c=10$, and
the same low-frequency behavior
($\varepsilon=10^{-12}$). Dashed: leading-order
memory-retaining tail. At this $\varepsilon$, the truncation
floor of the Drude--Lorentz curves stays below
$2\times10^{-12}$, under the plotted range.}
\label{S:fig:drude}
\end{figure*}

For a Drude--Lorentz spectral density, $C_I$ decays
exponentially, whereas $C_R$ keeps an algebraic $t^{-2}$
tail. A memoryless tail then vanishes at leading order, but
a memory-retaining one would not.
Figure~\ref{S:fig:drude} shows no algebraic tail for
$\xi=0$, $1$, and $2$: the Drude--Lorentz curves keep
falling exponentially out of the plotted range, more than
five orders of magnitude below the memory-retaining
prediction at late times, consistent with $W=1$
($|1-W|\lesssim10^{-6}$). If $\varepsilon$ is not small
enough, the truncation leaves a spurious plateau that can
be mistaken for a tail; unlike a Khalfin tail, its height
drops with $\varepsilon$ (for $\xi=0$, about
$2\times10^{-11}$ at $\varepsilon=10^{-10}$ and below
$10^{-12}$ at $\varepsilon=10^{-12}$).

\end{document}